\documentclass[11pt,letterpaper]{article}

\usepackage[margin=1in]{geometry}
\usepackage[T1]{fontenc}
\usepackage{lmodern}
\usepackage{amsmath,amssymb,amsthm,mathtools}
\usepackage{microtype,booktabs,enumitem,needspace}
\usepackage{xcolor,tikz}
\definecolor{ink}{RGB}{22,59,100}
\definecolor{refgreen}{RGB}{0,79,79}
\usepackage[colorlinks=true,linkcolor=ink,citecolor=refgreen,urlcolor=ink,
            bookmarksnumbered=true,pdfencoding=auto]{hyperref}
\usepackage{bookmark}
\bookmarksetup{open,openlevel=1,numbered}
\newcommand{\ZhuEmail}{930937337@mail.dlut.edu.cn}
\newcommand{\RenEmail}{rjk@dlut.edu.cn}
\newcommand{\LiuEmail}{1781415302@mail.dlut.edu.cn}
\hypersetup{pdftitle={Full Rank and the Cost of Ordering Set-Multilinear Branching Programs},
 pdfauthor={Zetong Zhu, Jiankang Ren, Qianli Liu},
 pdfsubject={Computational complexity},
 pdfinfo={Affiliation={Dalian University of Technology},
          AuthorEmails={Zetong Zhu <\ZhuEmail>, Jiankang Ren <\RenEmail>, Qianli Liu <\LiuEmail>}},
 pdfkeywords={algebraic branching programs, full rank, set-multilinear computation,
              interval ABPs, tensor networks, random walks}}
\setlist[enumerate]{label=\textup{(\roman*)},leftmargin=2em,topsep=4pt,itemsep=2pt,parsep=0pt}
\newtheorem{theorem}{Theorem}[section]
\newtheorem{lemma}[theorem]{Lemma}
\newtheorem{corollary}[theorem]{Corollary}
\newtheorem{proposition}[theorem]{Proposition}
\theoremstyle{definition}
\newtheorem{fact}[theorem]{Theorem}
\numberwithin{equation}{section}

\newcommand{\F}{\mathbb F}
\newcommand{\R}{\mathbb R}
\newcommand{\C}{\mathbb C}
\newcommand{\E}{\mathbb E}
\newcommand{\Z}{\mathbb Z}
\newcommand{\calP}{\mathcal P}
\newcommand{\calW}{\mathcal W}
\newcommand{\ord}{\mathrm{ord}}
\newcommand{\inter}{\mathrm{int}}
\newcommand{\eps}{\varepsilon}
\newcommand{\olF}{\overline{\mathbb F}}
\newcommand{\ip}[2]{\langle #1,#2\rangle}
\newcommand{\norm}[1]{\lVert #1\rVert}
\newcommand{\ceil}[1]{\lceil #1\rceil}
\newcommand{\floor}[1]{\lfloor #1\rfloor}
\newcommand{\ind}{\mathbf 1}
\newcommand{\eqwire}[1]{\sum_{a=1}^{#1}e_a\otimes e_a}
\DeclareMathOperator{\rank}{rank}
\DeclareMathOperator{\Var}{Var}
\DeclareMathOperator{\TV}{TV}

\newcommand{\simi}{\mathcal W_A^{\inter}}
\newcommand{\simp}{\mathcal W_A^{+}}
\newcommand{\termcap}{\mathcal N_{A,B}}
\newcommand{\partref}[1]{Part~\ref{#1}}
\newcommand{\step}[1]{\par\smallskip\noindent\textit{#1.}\enspace}
\newcommand{\authoremail}[1]{{\small\href{mailto:#1}{\texttt{#1}}}}
\title{Full Rank and the Cost of Ordering\\Set-Multilinear Branching Programs}
\author{Zetong Zhu & Jiankang Ren & Qianli Liu\\[2pt]
  \authoremail{\ZhuEmail} & \authoremail{\RenEmail} & \authoremail{\LiuEmail}\\[4pt]
  \multicolumn{3}{c}{\normalsize Dalian University of Technology}}
\date{}
\makeatletter
\renewcommand{\@maketitle}{%
  \begin{center}
    {\LARGE\bfseries\@title\par}
    \vspace{.85em}
    {\large\setlength{\tabcolsep}{11pt}%
     \begin{tabular}[t]{@{}ccc@{}}\@author\end{tabular}\par}
  \end{center}\vspace{.2em}}
\renewcommand\section{\@startsection{section}{1}{0pt}%
  {-2.7ex plus -.6ex minus -.2ex}{1.35ex plus .2ex}%
  {\normalfont\Large\bfseries}}
\renewcommand\subsection{\@startsection{subsection}{2}{0pt}%
  {-2.3ex plus -.5ex minus -.2ex}{1ex plus .2ex}%
  {\normalfont\large\bfseries}}
\renewcommand\paragraph{\@startsection{paragraph}{4}{0pt}%
  {1.9ex plus .5ex minus .2ex}{-.6em}{\normalfont\normalsize\bfseries}}
\newcommand{\paperpart}[2]{%
 \clearpage
 \refstepcounter{part}\def\@currentlabelname{#1}\label{#2}%
 \addcontentsline{toc}{part}{\protect\numberline{\thepart}#1}%
 \noindent{\large\scshape Part \thepart}\quad
 {\Large\bfseries #1}\par\nobreak
 \vspace{.35em}\hrule height .5pt\relax\nobreak}
\makeatother
\allowdisplaybreaks[1]
\newcommand{\displayspacing}{%
  \setlength{\abovedisplayskip}{7pt plus 2pt minus 3pt}%
  \setlength{\belowdisplayskip}{7pt plus 2pt minus 3pt}%
  \setlength{\abovedisplayshortskip}{2pt plus 2pt}%
  \setlength{\belowdisplayshortskip}{5pt plus 2pt minus 2pt}}

\begin{document}
\maketitle
\begin{abstract}
For even $d$ and any infinite field, the minimum size of a sum of interval multilinear
algebraic branching programs (ABPs) computing a polynomial of full coefficient rank
across every equipartition of $d$ variables is $2^{(c+o(1))d^{1/3}}$. For sums of
ordered ABPs the corresponding constant is $(3/2)(\pi^2/(4\ln 2))^{1/3}$ and is
strictly larger than $c$. We characterize $c$ by the probability that two independent
random walks admit an interleaving of bounded discrepancy. For set-multilinear ABPs on
$d$ blocks of at most $n$ variables, put $h=\log_2 n$. For $d\ge h$ we give an explicit
polynomial-size source requiring total width $2^{\Omega((dh^2)^{1/3})}$ even for sums
of interval ABPs. Using Euclidean tensor prices, we prove that for $d=\Theta(h)$ the
worst-case total width of an ordered simulation is $2^{d\log_2 d+O(d)}$. For $d$
polynomially bounded in $n$, this cost is superpolynomial exactly when
$d=\omega(h/\log_2 h)$. The ordering lower bounds extend to sums of tree tensor
networks of maximum degree three.
\end{abstract}
\displayspacing

\section{Introduction}\label{sec:intro}

An ordered algebraic branching program (ABP) reads its variables in one
fixed order. An interval ABP can extend the set of variables read so far
at either end of an interval in a fixed order. In a sum of such programs,
each summand may choose a different order. How small can such a sum be
if its output has full rank across every
equipartition? How large a sum is needed to simulate a given small
set-multilinear ABP whose paths may read the blocks in different orders?

\paragraph{Minimum size at full rank.}
For even $d$, the coefficient matrix of a multilinear polynomial across
an equipartition has $2^{d/2}$ rows and columns, indexed by squarefree
monomials on the two sides. Full rank means that every such matrix is
invertible~\cite{Raz}. Let $S_{\ord}(d)$ and $S_{\inter}(d)$ be the
minimum total vertex counts for sums computing a full-rank polynomial
on $d$ variables, in the two models respectively. Fabris, Limaye, Srinivasan and
Yehudayoff~\cite[Theorem~29]{FLSY} proved
$S_{\inter}(d)\ge 2^{\Omega(d^{1/5})}$. We determine the leading term
of both logarithms. We write $\log=\log_2$ and use $\ln$ for natural logs.

\begin{theorem}[Full rank]\label{th:full}
Over any infinite field, as $d$ tends to infinity through even integers,
\[
\begin{aligned}
 \log S_{\ord}(d)&=c_{\ord}d^{1/3}+O(\log d),\\
 \log S_{\inter}(d)&=c_{\inter}d^{1/3}
      +O\big(d^{1/6}\sqrt{\ln(2d)}\big),
 \qquad 0<c_{\inter}<c_{\ord}=
 \frac32\left(\frac{\pi^2}{4\ln 2}\right)^{1/3}.
\end{aligned}
\]
The lower bounds hold over every field. Homogeneous polynomials of degree
$d/2$ attain the upper bounds. The same estimates hold for total width.
\end{theorem}

Section~\ref{sec:rate} characterizes $c_{\inter}$ by a random walk
probability. Thus some full-rank polynomials require
$2^{\Omega(d^{1/3})}$ times as many vertices in ordered as in interval sums.

\paragraph{Ordering a prescribed computation.}
Let $h=\log n$, where $n\ge2$ bounds the size of each of $d$ variable
blocks. A set-multilinear ABP reads a linear form from each block.
The total width of a sum is the sum of the maximum layer widths.
For sources of size at most $(nd)^A$, let $\calW_A(n,d)$ be the maximum,
over their outputs, of the minimum total width of an ordered sum.

\begin{theorem}[Interval simulation lower bound]\label{th:interval}
For $d\ge h\ge1$ and sufficiently large $d$, an explicit polynomial
with coefficients in $\{0,1\}$ has a polynomial-size set-multilinear
ABP and requires total width $2^{\Omega((dh^2)^{1/3})}$ in any sum of
interval ABPs. This holds over every field, also for border computation,
and over $\R$ or $\C$ for any fixed relative coefficient error below one.
\end{theorem}

Bhargav, Dwivedi and Saxena~\cite[Proposition~2.3]{BDS} gave a
$d!s$ upper bound for a general size-$s$ ABP computing a set-multilinear
polynomial. Chatterjee, Kush, Saraf and Shpilka~\cite[Theorems~1.4$'$, 1.8]{CKSS}
obtained superpolynomial lower bounds for $d=\omega(\log n)$ and an
exponential separation for polynomial-width summands in that range.

\begin{theorem}[Ordering cost]\label{th:ordering}
Fix $C>0$ and a sufficiently large constant $A$. Let $n,d\to\infty$
with $d\le n^C$. The following statements hold over every field.
The lower bounds use the Euclidean price theorem (Theorem~\ref{fact:E}).
\begin{enumerate}
\item For $d=O(h)$ an explicit family requires total width
$d!\,2^{-O(d)}$. For $d=\Theta(h)$,
$\log\calW_A(n,d)=d\log d+O(d)$.
\item $\calW_A(n,d)$ is superpolynomial if and only if
$d=\omega(h/\log h)$.
\item For fixed $B\ge A$, with each width bounded by $(nd)^B$,
the worst-case number of summands is $\min(d,h)^d 2^{\pm O(d)}$.
The lower bound holds for every fixed $B>0$.
\end{enumerate}
\end{theorem}

\begin{table}[ht]
\centering
\caption{Bounds on logarithmic complexity. The first three rows give minima for
full rank over infinite fields. The remaining rows give worst-case
simulation bounds for $d\le n^C$. A shared entry gives both bounds.}\label{tab:overview}
\small
\setlength{\tabcolsep}{3pt}
\renewcommand{\arraystretch}{1.27}
\begin{tabular*}{\linewidth}{@{\extracolsep{\fill}}llcccr@{}}
\toprule
Model and cost & Range & Lower & Upper & Input & Result\\
\midrule
$\log S_\star$ & $d$ even &
\multicolumn{2}{c}{$(c_\star+o(1))d^{1/3}$} & --- & Thm.~\ref{th:full}\\
$\log t_\star(x)$ & $x>0$ fixed &
\multicolumn{2}{c}{$(\rho_\star/(x^2\ln2)+o(1))d^{1/3}$} & --- & Cor.~\ref{cor:terms}\\
$\log S_\star(d,q)$ & $q\ge2$ &
\multicolumn{2}{c}{$\Theta(\max\{w,(dw^2)^{1/3}\})$} & --- & Cor.~\ref{cor:q}\\
\midrule
$\log\simi$ & $d\ge h$ &
$\Omega((dh^2)^{1/3})$ & $O(h\sqrt d)$ & --- & Thm.~\ref{th:interval}\\
$\log\simp$ & $h\le d\le h^2$ &
\multicolumn{2}{c}{$d\log(h^2/d)+O(d)$} & --- & Cor.~\ref{cor:positive}\\
$\log\simp$ & $d\ge h^2$ &
\multicolumn{2}{c}{$\Theta(h\sqrt d)$} & --- & Cor.~\ref{cor:positive}\\
$\log\calW_A$ & $d=\Theta(h)$ &
\multicolumn{2}{c}{$d\log d+O(d)$} & E & Thm.~\ref{th:ordering}\\
$\log\termcap$ & $B\ge A$ &
\multicolumn{2}{c}{$d\log\min(d,h)+O(d)$} & E & Thm.~\ref{th:ordering}\\
$\log\calW_A$ & $d\ge h\sqrt a$ &
$\Omega((h^2ad)^{1/3})$ & $O(h\sqrt d)$ & E & Cor.~\ref{cor:ranges}\\
\bottomrule
\end{tabular*}
\par\medskip
\begin{minipage}{\linewidth}\small
$\star\in\{\ord,\inter\}$, $c_\star=\frac32(2\rho_\star/\ln 2)^{1/3}$,
$w=\log q$ for $q$ coordinates per block, and $t_\star(x)$ counts terms of width at most $2^{xd^{1/3}}$.
The superscripts $\inter$ and $+$ denote interval simulation and
nonnegative ordered simulation of nonnegative sources, respectively.
$\termcap$ counts ordered terms under the cap in Theorem~\ref{th:ordering}.
Here $a=h/\sqrt{\log(2h)}$. E denotes Theorem~\ref{fact:E} for
exact lower bounds. A dash denotes no use of tensor geometry.
For fixed relative error the rows marked E also use
Theorem~\ref{fact:C}. The simulation upper bounds follow from
Proposition~\ref{prop:group} and the permutation construction.
\end{minipage}
\end{table}

\clearpage
\subsection{Technical overview}\label{sec:overview}

\paragraph{Full rank.}
Color the two sides of a cut by opposite signs. If an order keeps all
prefix sums in $[-k,k]$, a stack of $k$ bits suffices to realize a
matching across the cut. A single graph works for every coloring it
covers, with different specializations of its weights. Simultaneous
nonvanishing of the determinants gives a common choice of weights.
Reading an interval from a gap interleaves two disjoint arms. A cut
is covered when two walks can be kept within distance $k$.

\paragraph{The leading constants.}
Rank can accumulate across many summands. We therefore bound the mean
rank of a summand divided by its width. A two-state recurrence chooses
where to cut each path so that the loss of rank on the segments pays
for the states at the cuts. Paths for which this fails stay in a band
whose center has small total variation. They have, to leading order,
the same probability cost as paths confined to a fixed band.
The two models differ because exchanging two consecutive blocks of
walk steps preserves the endpoint and can prevent an exit.

\paragraph{Small sources.}
In the full-rank problem the polynomial is chosen together with its
representation. For simulation lower bounds, auxiliary variables in the source
select a matching or record the order of a path.
Restricting them leaves a product of equalities. In
Theorem~\ref{th:interval} opposite signs on each matched pair give
a permutation matrix. We control the dependence between the two arms
by counting pairs internal to short segments. For $d=n$ this yields the exponent
$\Omega(n^{1/3}(\log n)^{2/3})$ for interval sums.
The ordered-sum exponents in~\cite[Theorems~1.6, 1.6$'$]{CKSS} are
$\Omega(n^{1/3})$ for a polynomial in $\mathrm{VP}$ and
$\Omega(n^\delta)$ for one in $\mathrm{VBP}$, for some $\delta\ge1/100$.

\paragraph{Ordering by tree partitions.}
For a fixed path record we place the ends of each equality at opposite
points, following~\cite[Section~3]{PTG}. Each summand can optimize
its internal sites independently while keeping the same outputs.
Consequently one summand must satisfy the bounds from every partition
of its tree. We count the paths compatible with a given tree by
encoding their successors at several scales. This yields
Theorem~\ref{th:ordering} and
$\log\calW_A(n,d)=(1+o(1))d\log h$ for $d\ge h$ with $d=h^{1+o(1)}$.
At higher degrees we use short descriptions of matchings and random
directions. The lower bounds hold for trees of maximum degree three.
Theorems~\ref{fact:E} and~\ref{fact:C} specify the external results
used for exact, border and fixed-error computation.

\section{Models and notation}\label{sec:models}

We write $[d]=\{1,\ldots,d\}$ and use $\lesssim$ for inequalities up
to a constant factor. Constants may depend on fixed degree, source
size and error parameters.

\paragraph{Programs and sums.}
A set-multilinear polynomial in $X_1,\ldots,X_d$ is a linear combination
of monomials choosing one variable per block. We identify it with its
coefficient tensor. A set-multilinear ABP is a layered directed graph
with a source and a sink. A vertex $v$ in layer $i$ has a label
$Y_v\subseteq[d]$ of size $i$. Each edge $(u,v)$ adds a single index
$j$ to $Y_u$ and carries a homogeneous linear form in $X_j$.
The output is the sum of the products of edge labels along source--sink
paths. Parallel edges may be combined.

For an ordered ABP the vertex labels are prefixes of one permutation.
For an interval ABP they are intervals of one permutation, including
the empty interval~\cite{AR,FLSY}. In the ordinary multilinear model
each block has coordinates $1,x_j$, so a transition carries $a+b x_j$.
The inclusion $Y_u\subset Y_v$ holds also for constant transitions
\cite[Definition~5.8 and Section~5.5]{FLSYlong}.
Our lower bounds allow cyclic intervals. The constructions use linear
intervals.

Each of the $t$ terms of a sum has its own permutation. Let $W_j$ be
the largest layer size of term $j$, including the end layers, and write
\[
 W=\max_j W_j,\qquad T=\sum_{j=1}^t W_j.
\]
Size counts vertices, so a sum has size between $T$ and $(d+1)T$.
Our constructions also give the stated asymptotic size bounds when
edges are counted. For fixed $\F$, let $\mathcal A_A(n,d)$ denote the
outputs of size at most $(nd)^A$ set-multilinear ABPs with block sizes
at most $n$. For $\star\in\{\ord,\inter\}$ write $T_\star(P)$ for the
minimum total width of a sum for $P$. Thus
\[
 \calW_A(n,d)=\max_{P\in\mathcal A_A(n,d)}T_{\ord}(P),\qquad
 \simi(n,d)=\max_{P\in\mathcal A_A(n,d)}T_{\inter}(P).
\]
Use $\simp$ for the first maximum with nonnegative real sources and
nonnegative simulations, and $\termcap$ for the corresponding maximum
of the minimum number of ordered summands of width at most $(nd)^B$
over unrestricted sources in $\mathcal A_A(n,d)$.

\paragraph{Flattenings.}
For a block set $U$, denote by $Y_{(U)}$ the flattening with row indices
in $U$ and column indices in its complement. Each term factoring over
disjoint block sets gives a Kronecker product up to row and column
permutations. Thus ranks multiply. A coloring $f:[d]\to\{-1,1\}$
is balanced if $\sum_i f(i)=0$. Write $f(U)=\sum_{i\in U}f(i)$ and
$M_f(P)=P_{(f^{-1}(1))}$. In the ordinary multilinear model set
\[
 R_f(P)=2^{-d/2}\rank M_f(P).
\]
The entries of $M_f(P)$ are coefficients of $x_Ix_J$, where
$I\subseteq f^{-1}(1)$, $J\subseteq f^{-1}(-1)$ and
$x_I=\prod_{i\in I}x_i$. Full rank means $R_f(P)=1$ for every
balanced $f$. More generally, for $q$ coordinates per block, a factor
on $v$ blocks of sign sum $z$ has rank at most $q^{(v-|z|)/2}$.
We will use this bound on consecutive segments of paths.

\paragraph{Tree tensor networks.}
Each block labels one vertex of a tree of maximum degree three, with
at most one block per vertex. Contract arbitrary local tensors on the
tree edges. Width is the largest edge dimension (at least one), excluding
physical indices. A path gives an ordered ABP. Edge dimensions bound
the ranks across the induced cuts. Conversely, root the tree and use
as each edge space the column space of the flattening with descendant
blocks as rows. A projection onto each child space fixes the tensor.
These projections commute, so the parent space lies in the product
of the child spaces and the local physical space. Choosing bases gives
the network, as for prefix ranks on a path~\cite{Nisan}. Absorb
unlabelled leaves and suppress unlabelled vertices of degree two.
The remaining tree has $O(d)$ vertices.

\paragraph{Border complexity and error.}
For a given budget the border model takes the Zariski closure of the
attainable coefficient tensors over $\olF$. There are finitely many
graph formats at fixed size. Thus a separating test may depend on
the format. Rank sublevels are closed by the minor equations.
Over $\R$ and $\C$, for $Y\ne0$ and $0\le\eps<1$ put
\[
 \gamma(X,Y)=\frac{|\ip{X}{Y}|}{\norm X_F\norm Y_F},\qquad
 \gamma(0,Y)=0,\qquad \lambda=1-\eps^2.
\]
Projection on the line spanned by $X$ shows that
$\norm{X-Y}_F\le\eps\norm Y_F$, $\eps<1$, implies $\gamma^2\ge\lambda$.
Unless specified otherwise, the relative error is fixed.

\paperpart{Full rank and elementary ordering bounds}{part:one}

\section{Balanced chains and full rank}\label{sec:full}

For even $d$, a complete chain adds one element at a time from
$\varnothing$ to $[d]$. Its discrepancy for $f$ is the largest $|f(U)|$
over its members~\cite{FLSY}. At level $k$, a permutation covers $f$ if its prefix chain
has discrepancy at most $k$ (ordered model), or if some interval
chain has discrepancy at most $k$ (interval model). We first prove the
exponent $1/3$. Sections~\ref{sec:rate} and~\ref{sec:average} determine
the leading constants.

\subsection{Realizing a family of cuts}

The matching polynomial and the simultaneous specialization below
follow the method of~\cite[Theorems~24--26]{FLSY}. To retain the
prescribed sets on a chain of discrepancy $k$, we store at most $k$
bits.

\begin{lemma}\label{lem:stack}
Let a layered graph have subset labels, with source label
$\varnothing$ and sink label $[d]$. Each edge adds one element.
There is a parameterized multilinear ABP on at most $2^{k+1}-1$
copies of each vertex, with the same set labels, whose output is
homogeneous of degree $d/2$ or zero. For each balanced coloring for which
a source--sink path has discrepancy at most $k$, some specialization to
$\{0,1\}$ gives full rank across that coloring.
\end{lemma}
\begin{proof}
Along a suitable path, push the current position on a stack if it is
empty or its top has the current sign. Otherwise pair the current
position with the top and pop. The positions on the stack have the
same sign and their number equals the absolute prefix sum. The stack
ends empty and the resulting perfect matching $M$ pairs opposite signs.
Thus $\prod_{\{i,j\}\in M}(x_i+x_j)$ has a permutation matrix at $f$.

The ABP stores a string of at most $k$ bits, with empty string at source
and sink. For each original edge $e$ adding $i$, use the transitions
\[
 s\longrightarrow sb\quad\text{with label }u_e x_i^b,\qquad
 sb\longrightarrow s\quad\text{with label }v_e x_i^{1-b},
 \qquad b\in\{0,1\}.
\]
Ignore transitions leaving the allowed heights. Every complete path
selects one variable per push--pop pair. To specialize, set both
parameters off the chosen path to zero. On that path give the prescribed
operation weight one and the other zero. Summing the bit choices gives
exactly the matching polynomial. The chosen operations determine which
positions are paired, so no variable indices need to be stored.
\end{proof}

\begin{proposition}[Simultaneous specialization]\label{prop:spec}
If $t$ permutations cover all balanced colorings at discrepancy $k$,
a degree-$d/2$ homogeneous full-rank polynomial over any infinite field
has a sum of size $O(td2^k)$ for prefix chains or $O(td^2 2^k)$ for
interval chains, respectively.
\end{proposition}
\begin{proof}
For each permutation take its prefix chain or its graph of all intervals
with one-element extensions. Give the $t$ copies in Lemma~\ref{lem:stack}
disjoint parameters and write $P(X;z)$ for their sum. Fix $f$. Turn
off all but one covering graph. The lemma specializes
$\det M_f(P(X;z))$ to $\pm1$, so the determinant is not identically
zero. The product of these determinants, one per complementary pair
of colorings, is nonzero. A common specialization therefore exists.
Each edge has parameter degree one, so the product has degree at most
$d2^{d/2}\binom d{d/2}/2$. A finite field larger than this bound also
suffices, by the univariate root bound applied successively.
The two graphs have $O(d)$ and $O(d^2)$ vertices and edges, respectively,
before the stack is added.
\end{proof}

\Needspace{7\baselineskip}
\begin{corollary}\label{cor:system}
If a set system $\mathcal X$ contains, for each balanced coloring, a
complete chain of discrepancy at most $k$, then over an infinite field
a full-rank polynomial has a multilinear ABP with at most
$(2^{k+1}-1)|\mathcal X|$ vertices and $O(d2^k|\mathcal X|)$ edges,
using only labels in $\mathcal X$.
\end{corollary}
\begin{proof}
Use all one-element extensions in $\mathcal X$ and the preceding
specialization. There are at most $d$ extensions per set.
\end{proof}

The conversion in~\cite[Theorem~26]{FLSY} uses a factor
$\sum_{i=0}^k\binom di$ by first passing to discrepancy one.
Corollary~\ref{cor:system} and the converse
in~\cite[Theorem~28]{FLSY} show that polynomial-size general
multilinear ABPs for some full-rank family over an infinite field
exist if and only if polynomial-size $O(\log d)$-balanced-chain
set systems exist. The converse uses the layering lemma
of~\cite[Lemma~5.12]{FLSYlong}.

For the set system construction, $d^2+d$ parameters suffice.
Weight every step $i$ reading $x_j$ by $w_{ij}$
and multiply pushes at step $i$ by an additional $v_i$.
The parameters $w_{ij}$ select one chain. Setting $v_i=1$ precisely
at its desired push times selects those operations, since each
complete path pushes exactly $d/2$ times.

\subsection{Two random walks and interval chains}

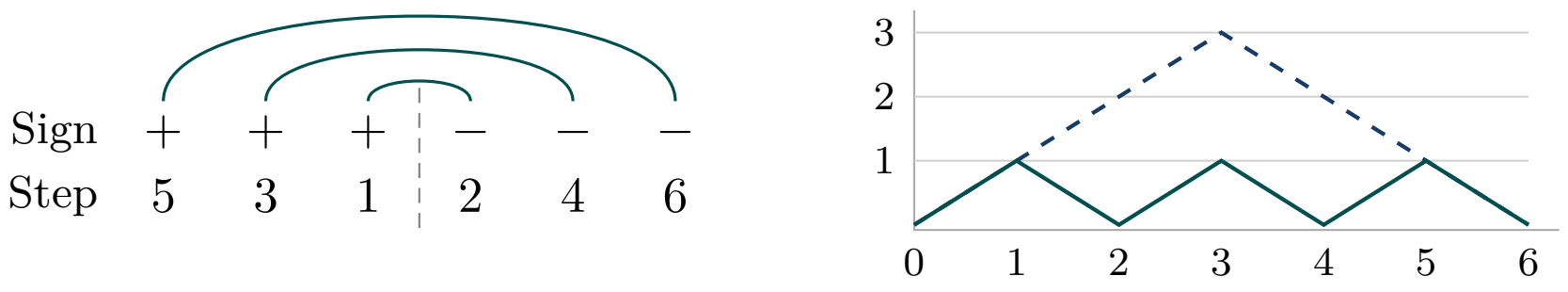
\begin{figure}[ht]
\centering
\begin{tikzpicture}[x=0.72cm,y=0.45cm,font=\small]
 \foreach \i/\s/\time in {1/+/5,2/+/3,3/+/1,4/-/2,5/-/4,6/-/6}{
   \node[inner sep=0] at (\i,1.45) {$\s$};
   \node[inner sep=0] at (\i,0.45) {$\time$};
 }
 \draw[densely dashed,gray] (3.5,-.05)--(3.5,2.18);
 \node[left,font=\footnotesize] at (.55,1.45) {Sign};
 \node[left,font=\footnotesize] at (.55,.45) {Step};
 \foreach \a/\b/\height in {1/6/3.7,2/5/3,3/4/2.35}{
   \draw[refgreen,semithick] (\a,1.93) .. controls
          (\a,\height) and (\b,\height) .. (\b,1.93);
 }
 \begin{scope}[xshift=6cm]
 \draw[gray!65] (0,3.35)--(0,-.08)--(6.3,-.08);
 \foreach \i in {1,2,3} {
   \node[left,font=\scriptsize] at (0,\i) {$\i$};
   \draw[gray!35] (0,\i)--(6,\i);
 }
 \draw[ink,thick,dashed] (0,0)--(3,3)--(6,0);
 \draw[refgreen,thick] (0,0)--(1,1)--(2,0)--(3,1)--(4,0)--(5,1)--(6,0);
 \foreach \i in {0,...,6} \node[below,font=\scriptsize] at (\i,-.08) {$\i$};
 \end{scope}
\end{tikzpicture}
\caption{On $+++---$, reading from the central gap in the indicated order
pairs opposite signs. The partial sums have maximum one (solid), compared
with three in left-to-right order (dashed).}
\label{fig:arms}
\end{figure}

Fix a gap in the order. Reading outwards from this gap interleaves the
left arm in reverse order with the right arm in forward order.
The current interval sum is the sum of the two partial sums
(Figure~\ref{fig:arms}).

Let $U,V$ be independent simple symmetric walks of lengths $l,r$
starting at zero, $l+r=N$. Their discrete Fr\'echet distance is the
minimum, over grid paths from $(0,0)$ to $(l,r)$ using steps
$(1,0),(0,1)$, of $\max |U_i-V_j|$ on the path.
The reduction to two walks is due to~\cite[Lemmas~21--22]{FLSY}.
We use only regularly spaced samples of the longer walk.

\begin{lemma}[Small deviations for two walks]\label{lem:walk}
For every integer $k\ge1$,
\[
 e^{-C N/k^2}\le\Pr(d_F(U,V)\le k)\le 2e^{-cN/k^2}.
\]
\end{lemma}
\begin{proof}
\step{Upper bound} Suppose $l\ge N/2$. Take $L=32k^2$, $m=\floor{l/L}$ and
$z_j=U_{jL}$. For success, $V$ must visit
$I_j=[z_j-k,z_j+k]$ in order, at nondecreasing times.
Condition on all of $U$. Extend $V$ indefinitely and take $\tau_0=0$,
$\tau_j$ its first visit to $I_j$ at or after $\tau_{j-1}$.
These are stopping times after conditioning, and greedy visits occur
no later than any feasible visits, by induction.

For the hitting time $H_b$ of a positive integer $b$,
$\E(\cosh\theta)^{-H_b}=e^{-\theta b}$ for $\theta>0$.
Stop $e^{\theta V_t}(\cosh\theta)^{-t}$ at $H_b\wedge M$.
On nonarrival its contribution is at most
$e^{\theta b}(\cosh\theta)^{-M}$, which tends to zero.
By symmetry the identity holds in either direction.
Consecutive intervals are at distance at least
$(|z_j-z_{j-1}|-2k)_+$. Conditioning successively at the visits gives
\[
 \Pr(\tau_m\le r\mid U)
 \le e^{N\theta^2/2}\prod_{j=1}^m
 \exp\{-\theta(|z_j-z_{j-1}|-2k)_+\}.
\]
Here $\ln\cosh\theta\le\theta^2/2$. The sampled increments of $U$
are independent. Each has second moment $L$ and fourth moment
$3L^2-2L$. By Cauchy--Schwarz the probability of absolute value at
least $\sqrt{L/2}=4k$ is at least $1/12$.
Averaging the last display gives at most
$\exp(N\theta^2/2-m(1-e^{-2k\theta})/12)$.
Take $\theta=1/(768k)$ and use $m\ge N/(64k^2)-1$ and
$1-e^{-2k\theta}\ge k\theta$.

\step{Lower bound} Fix a grid path. Its difference process is
a simple walk. On the integers $[-k,k]$ let $K_k$ have entries $1/2$
between neighbors and zero elsewhere. With $\theta_k=\pi/(2k+2)$
and $v_i=\cos(i\theta_k)$ we have $K_k v=(\cos\theta_k)v$.
Since $0<v_i\le1$ and $v_0=1$, survival for $N$ steps has probability
at least $\cos^N\theta_k\ge e^{-C N/k^2}$.
\end{proof}

\subsection{The exponent for full rank}

\begin{proposition}\label{prop:rough}
Over infinite fields $S_{\inter}(d)$ and $S_{\ord}(d)$ are both
$2^{\Theta(d^{1/3})}$. The lower bound holds over any field.
\end{proposition}
\begin{proof}
\step{Upper bound} For a random permutation of a fixed balanced coloring the signs form
a simple walk conditioned to return to zero. Since $d$ is even, the
spectral expansion of $(K_k^d)_{00}$ has nonnegative terms. Its first
term is at least $\cos^d\theta_k/(2k+1)$.
Thus the probability of prefix discrepancy at most $k$ is at least
$p=e^{-Cd/k^2}/(2k+1)$. With $\ceil{(d\ln2+1)/p}$ independent
permutations the expected number of uncovered colorings is less
than one. Proposition~\ref{prop:spec} gives
$\log S_{\ord}(d)\le k+O(d/k^2+\log d)$.

\step{Lower bound} Fix a cyclic order. Each interval chain
starts at a gap and interleaves two disjoint arms extending in opposite
directions. There are at most $d(d+1)$ choices of gap and arm lengths.
Under independent signs the arms are independent walks. Negating one
identifies the discrepancy with the maximum difference. By
Lemma~\ref{lem:walk}, conditioning on balance at cost $O(\sqrt d)$,
the probability of any such chain of discrepancy at most $k$ is at most
$C d^{5/2}e^{-cd/k^2}$.

For $t$ interval programs with $s$ vertices in total, if
$tC d^{5/2}e^{-cd/k^2}<1$, choose a balanced $f$ that excludes all
these chains. Group paths at their first vertex $v$ with
$|f(Y_v)|>k$. The first-visit condition affects only the prefix.
The suffix is free, so each vertex contributes a product on
$Y_v$ and its complement. If $Y_v$ has $a$ positive and $b$ negative
indices, its relative rank is at most
\[
 2^{\min(a,b)+\min(d/2-a,d/2-b)-d/2}=2^{-|a-b|}.
\]
Thus $s\ge2^{k+1}$ for full rank. In either case use $t\le s$ and
take $k=\ceil{d^{1/3}}$.
\end{proof}

\section{The exponential rate of the covering probability}\label{sec:rate}

For $k\ge1$ and even $N>0$, let $p_k(N)$ be the maximum, over
nonnegative arm lengths with sum $N$, of the probability that two
independent strings of fair signs can be interleaved within $[-k,k]$
and end at zero. The signs are sampled without conditioning. Define
\begin{equation}\label{eq:rate}
 I_k=\inf_{N>0\ \mathrm{even}}\frac{-\ln p_k(N)}{N}.
\end{equation}
We need a finite-length estimate uniform in $k$ and the behavior of
$I_k$ as $k$ grows.

\subsection{Fixed width}

\begin{lemma}\label{lem:finite}
The infimum in~\eqref{eq:rate} equals the limit as $N$ tends to
infinity through even integers. Uniformly in $N,k$,
\begin{align}
 c/k^2&\le I_k\le-\ln\cos\theta_k,\label{eq:tworate}\\
 -\ln p_k(N)&=NI_k+O(\ln(2N)+\ln(2k)).\label{eq:finite}
\end{align}
For fixed arm lengths of total length $L$, the probability of staying
in the band from any specified initial height, with no terminal
condition, is at most $C k^5 e^{-I_k L}$.
\end{lemma}
\begin{proof}
Concatenating two successful pairs of arms gives
$p_k(N+M)\ge p_k(N)p_k(M)$. Subadditivity of the negative logarithms
gives the limit. Apply Lemma~\ref{lem:walk} and the one-arm return
estimate in Proposition~\ref{prop:rough} for~\eqref{eq:tworate}.

\step{Subdivision} Let $U_k(L)$ maximize the probability for specified initial and final
heights in the band, over those heights and the two lengths summing
to $L$. Divide a successful interleaving of length $mL$ into $m$
pieces of length $L$. Record the first-arm length and final height
of each piece. For a fixed record the pieces use disjoint signs, so
for even $L$,
\[
 p_k(mL)\le[(L+1)(2k+1)U_k(L)]^m,\qquad
 U_k(L)\ge\frac{e^{-I_k L}}{(L+1)(2k+1)} .
\]

\step{Connecting walks} For each integer $|x|\le k$, some deterministic length at most $8k^2$
gives a walk from zero to $x$ inside the band with probability at
least $c/k^2$. For $x>0$, the probability of reaching $x$ before
$-k$ is $k/(k+x)$ and the expected time to either endpoint is $kx$,
by the linear and quadratic solutions of the first-step recursions.
Discard times greater than $8k^2$ by Markov's inequality and select
a remaining time. Use symmetry for $x<0$ and zero steps for $x=0$.
Time reversal and sign change give the same bound from $x$ to zero.

\step{Bounds for prescribed endpoints} For $N>16k^2$, use $L=N-16k^2$ and a maximizing event for $U_k(L)$.
Prepend and append these connecting walks on the first arm.
The remaining length is even by parity. Fill it with a one-arm
return inside the band, of probability at least $c/(2k+1)$ by the
cosine estimate. This yields~\eqref{eq:finite}, the reverse inequality
following from~\eqref{eq:rate}. For smaller $N$ use the one-arm bound.
Conversely, adding the two connecting walks to any specified endpoints,
even for odd $L$, gives $U_k(L)\le Ck^4 e^{-I_kL}$ by~\eqref{eq:rate}.
Sum over terminal heights for the last assertion.
\end{proof}

\subsection{Changing the width}

\begin{lemma}\label{lem:scaling}
The limit $\rho_{\inter}=\lim_{K\to\infty}K^2I_K$ exists. For $k\ge3$,
\begin{equation}\label{eq:sandwich}
 (k-2)^2(1-e^{-I_k})\le\rho_{\inter}\le(k+1)^2I_k .
\end{equation}
In particular $I_k=\rho_{\inter}/k^2+O(k^{-3})$.
\end{lemma}
\begin{proof}
Fix $k\ge3$ and send $K$ to infinity. On each arm, starting
from zero, mark each first displacement of absolute value $b$ from
the last marked position. The successive displacement signs
are independent fair signs, independent of all waiting times. This
follows by reflection of each stopped segment and independence
after each stopping time.

\step{From width $K$ to width $k$} Take $b=\ceil{K/(k-2)}$. During a successful
interleaving, replacing each arm by its last marked position
changes their sum by less than $2b$. Reading completed displacements in
order and dividing by $b$ thus gives an interleaving in $[-k,k]$,
possibly ending away from zero. Conditional on all waiting times,
if there are $J$ completed records the probability of success is
at most $C k^5e^{-I_k J}$ by Lemma~\ref{lem:finite}.

For one arm let $T_j$ be the time of mark $j$ and
$J_s=\max\{j:T_j\le s\}$. Put
$\alpha=b^{-1}\arccos(e^{-I_k})$ and $u=-\ln\cos\alpha$.
For a simple walk $S_t$, stop the martingale
$e^{ut}\cos(\alpha S_t)$ at $T_1\wedge M$.
The cosine is positive up to this time. Discard the term on
$T_1>M$ and let $M\to\infty$ to obtain
$\E e^{uT_1}\le1/\cos(b\alpha)=e^{I_k}$.
Thus $e^{uT_j-I_kj}$ is a nonnegative supermartingale.
Since $J_s+1\le s+1$ is a stopping time and $T_{J_s+1}>s$,
\[
 \E e^{-I_k J_s}\le e^{I_k-us}.
\]
Multiplication over the two arms gives $p_K(N)\le C k^5e^{2I_k-uN}$,
so $I_K\ge u$. Using $-\ln\cos\alpha\ge\alpha^2/2$ and
$1-\cos(b\alpha)\le b^2\alpha^2/2$ gives the left side of
\eqref{eq:sandwich} for the limit inferior.

\step{From width $k$ to width $K$} Take $b=\floor{K/(k+1)}\ge1$. Choose arm
lengths attaining $p_k(M)$ for even $M$, and run two finer walks
until they have the prescribed numbers of marks. For a successful coarse
interleaving, execute one whole stopped segment at a time in its
prescribed order. The inactive walk is at a marked position,
and the active one moves by at most $b$ within a segment. Hence
the sum stays in $[-K,K]$ and returns to zero.

For fixed $K,k$ each waiting time has mean $b^2$ by the exit-time
recursion. With probability tending to one as $M\to\infty$ the total
duration lies in $(1\pm\delta)b^2M$. This event is independent of
the displacement signs. Some deterministic pair of durations in this range
therefore has joint probability of those durations and coarse success
at least $p_k(M)/(C_K M^2)$. Dropping the stopping-time constraints
leaves a successful event for fixed lengths with even sum $N$.
Use $I_K\le-\ln p_K(N)/N$, let $M\to\infty$, then $\delta\downarrow0$.
This gives $I_K\le I_k/b^2$, hence the right side of~\eqref{eq:sandwich}
for the limit superior. The two bounds differ by $O(1/k)$ by
\eqref{eq:tworate}. Letting $k\to\infty$ proves the claims.
\end{proof}

For one arm, the return probability is $(K_k^N)_{00}$, with rate
$I_k^{\ord}=-\ln\cos\theta_k=\pi^2/(8k^2)+O(k^{-3})$.
Lemma~\ref{lem:finite} holds for this rate by the same connecting
walks. Set $\rho_{\ord}=\pi^2/8$.

\subsection{Strict comparison}

We allow two consecutive blocks of steps to exchange order. The
endpoint is unchanged. The gain in the probability of staying in
the band persists when this operation is repeated.

\begin{proposition}\label{prop:strict}
$\rho_{\inter}<\rho_{\ord}$.
\end{proposition}
\begin{proof}
Fix $\alpha=10^{-4}$ and take the largest even $m\le\alpha k^2$.
Take $k$ sufficiently large. Give each arm an independent
string of $m$ signs, denoted by $A,B$. On the even heights in
$[-k,k]$, let $B_k(i,j)$ be the probability that from $i$ at least
one of $AB,BA$ stays in the band and ends at $j$. Both orders have
the same endpoint. Reversing both strings and negating their signs
reverses the two candidate paths, so $B_k$ is symmetric.
Entrywise $B_k\ge H_k$, where $H_k$ is the restriction of $K_k^{2m}$
to even heights.

\step{A strict gain} For $0.45k\le i\le0.50k$ require the partial sums of $A$ to stay
within $k/20$ of $(2k/3)s/m$ at every step $s$ and those of $B$
within $k/20$ of the opposite line. Then $AB$ fails by the end of
its first block, whereas $BA$ stays in the band and ends at
$0.35k\le j\le0.60k$. In fact, its first block stays between
$i-2k/3-k/20$ and $i+k/20$, and its second between $i-2k/3-k/10$
and $i+k/10$.

This event has probability bounded below independently of $k$.
For $A$, temporarily give each sign mean $\mu=2k/(3m)$.
The maximal inequality for the squared centered walk bounds the
probability of leaving the prescribed strip by $400m/k^2<1/2$.
Inside the strip the likelihood ratio relative to fair signs is
$\prod_s(1+\mu A_s)\le\exp(\mu\sum_s A_s)\le e^{C/\alpha}$.
Argue symmetrically for $B$ and use independence.
Restrict the cosine vector $v$ to the even heights. Since
$H_kv=\cos^{2m}(\theta_k)v$, the Rayleigh quotient gives
\[
 \lambda_{\max}(B_k)\ge
 \frac{v^\top B_k v}{v^\top v}\ge\cos^{2m}(\theta_k)+\delta
\]
for a constant $\delta>0$. Indeed there are $\Omega(k)$ admissible
initial heights, $v_i,v_j$ on the displayed ranges are bounded below,
and $\norm v^2\le2k+1$.

\step{Iteration} For $J$ independent pairs of strings, allowing either order at each
pair gives success and return probability $(B_k^J)_{00}$.
This is at most $p_k(2mJ)$. The matrix $H_k$ connects successive
even heights, by using two steps to move and the rest in backtracking
pairs. Thus $B_k$ has a top eigenvector positive at zero, by taking
absolute values in the Rayleigh quotient and using connectivity.
Let $J$ tend to infinity through even integers in the spectral
expansion. It follows that $I_k\le-\ln\lambda_{\max}(B_k)/(2m)$.
Consequently
\[
 \rho_{\inter}\le
 -\frac1{2\alpha}\ln\left(e^{-2\alpha\pi^2/8}+\delta\right)
 <\frac{\pi^2}8 .\qedhere
\]
\end{proof}

\subsection{Permutations covering all cuts}

For the remainder of this section and Section~\ref{sec:average}, fix
$\star\in\{\ord,\inter\}$. Write $I_k$ for the rate in that model and
$\rho=\rho_\star$. In both cases $I_k=\rho/k^2+O(k^{-3})$.

\begin{proposition}\label{prop:cover}
The minimum number of permutations covering all balanced colorings at
discrepancy $k$, $1\le k\le d$, is $\exp(I_k d+O(\ln d))$ in each model.
Consequently
\begin{equation}\label{eq:coverupper}
 \log S_\star(d)\le k+\frac{I_k d}{\ln2}+O(\log d).
\end{equation}
\end{proposition}
\begin{proof}
In a fixed linear order choose the gap giving the arm lengths
attaining $p_k(d)$. Every interleaving gives an
interval chain. Conditioning on balance increases the probability
of the successful return event. Conversely use the $d(d+1)$ choices
of gap and lengths as in Proposition~\ref{prop:rough}. For a single
chain just use one arm. By~\eqref{eq:finite} the covered fraction $p$
has $-\ln p=I_kd+O(\ln d)$. Symmetry and the random covering argument
give bounds $1/p$ and $\ceil{(d\ln2+1)/p}$. Apply Proposition~\ref{prop:spec}.
\end{proof}

Taking $k$ nearest to $(2\rho d/\ln 2)^{1/3}$ proves the upper bound
of Theorem~\ref{th:full} with additive error $O(\log d)$.

\section{Average relative rank}\label{sec:average}

We bound the mean relative rank per unit of width. Cutting at sign
changes gives a product decomposition of the program. Cutting when
a moving center has traveled a prescribed distance gives a probability
bound for paths with small rank loss.

\subsection{Choosing cuts on a path}

For a path with successive signs $u_1,\ldots,u_d$ and an integer $L>0$
define
\begin{equation}\label{eq:score}
 \mathcal D_L=\max_{\sigma\in\{\pm1\}^d}
 \left(\sum_{i=1}^d\sigma_i u_i-2L\,m(\sigma)\right),
 \qquad m(\sigma)=|\{i<d:\sigma_i\ne\sigma_{i+1}\}|.
\end{equation}
Cutting at the sign changes of $\sigma$ costs one state per cut.
We will need the optimal cut positions to vary from path to path.

\begin{lemma}[Clipping the partial sums]\label{lem:clip}
Put $b_0=0$ and
\[
 b_i=\max(-L,\min(L,b_{i-1}+u_i)),\qquad
 H_i=\sum_{j=1}^i|b_{j-1}+u_j-b_j|.
\]
Then $\mathcal D_L=H_d+|b_d|$. A fixed tie-breaking rule selects
a unique optimizer $\sigma$. Its validity can be checked locally with
$O(d^2)$ extra states per vertex.
\end{lemma}
\begin{proof}
Let $F_i(s)$ be the optimum on the first $i$ positions with last sign
$s$, and $F_0(\pm1)=0$. Then
\[
 F_i(s)=su_i+\max(F_{i-1}(s),F_{i-1}(-s)-2L).
\]
Writing $a_i$ for the mean of the two values and $d_i$ for half
their difference, positive sign first, the recurrence clips $d_{i-1}$
to $[-L,L]$ before adding $u_i$. Inductively this gives
$d_i=b_{i-1}+u_i$ and $a_i=a_{i-1}+(|d_{i-1}|-L)_+$.
Thus $\max_s F_d(s)=a_d+|d_d|=H_d+|b_d|$.
Store $F_i(+1),F_i(-1),\sigma_i$ at layer $i$. The two integers
are in $[-d,d]$ by comparison with constant signs. At the last layer
choose the larger value, preferring $+1$ on ties. In the recurrence
choose the maximizing predecessor, preferring no switch on ties.
The values are unique in the forward direction and the signs are
unique in the reverse direction. Check both rules on each edge,
omitting the predecessor sign test at the first step.
\end{proof}

\begin{lemma}[Cutting at the sign changes]\label{lem:cutscore}
Fix a balanced $f$ and a program $A$ of width at most $W$.
If $L\ge\log W+12\log(2d)$ and every path has $\mathcal D_L\ge D$, then
\[
 R_f(A)\le d^{O(1)}2^{-D/2}.
\]
\end{lemma}
\begin{proof}
Augment the states as in Lemma~\ref{lem:clip}, keeping the original
edge labels. For each path record the switch layers, the complete
augmented vertex immediately before each switch, and the final
augmented state. For $m$ switches there are at most
$32d^3(32d^3W)^m$ records, since we choose one layer, one original
vertex on that layer and at most $2(2d+1)^2$ labels per switch.
The signs on the intervening segments are fixed by the terminal sign
and the switches.

Given a nonempty record, the variables on each segment are the
difference of its endpoint sets. Assign the predecessor test across a
switch to the first edge of the following segment. All local paths
consistent with the record can then be concatenated freely. Uniqueness
in Lemma~\ref{lem:clip} prevents multiple counting. The contribution
is a product of the local sums. For a segment on $a$ variables with
sign sum $z$, the matrix rank is at most $2^{(a-|z|)/2}$.
The sum of the absolute sign sums is at least $D+2Lm$ by
\eqref{eq:score}. Hence the relative rank for one record is bounded
by $2^{-D/2-Lm}$. Sum the geometric series, using $32d^3W2^{-L}<1/2$.
\end{proof}

\subsection{Paths of small total loss}

\begin{lemma}\label{lem:smallloss}
Let $z=d^{1/3}$, $0<a<b<\infty$ and $B>0$ be fixed, and
$az\le L\le bz$. Under a uniform balanced coloring the probability
that one program has a path with $\mathcal D_L\le Bz$ is at most
\[
 \exp\left(-\frac{\rho d}{L^2}+O_{a,b,B}(\sqrt{z\ln(2d)})\right).
\]
\end{lemma}
\begin{proof}
Along such a path put $S_i=\sum_{j\le i}u_j$ and $c_i=S_i-b_i$.
The total variation of $c_i$ is $H_d\le Bz$.
Put $l=\ceil{\sqrt{z\ln(2d)}}$ and split after every $l$ units of
variation. This gives at most $1+Bz/l$ pieces. In a piece starting
at time $p$, $|S_i-c_p|\le L+l$ throughout. Thus starting from
offset $b_p$ the piece stays in the band of radius $L+l$.

Before conditioning on balance, record the initial gap, the numbers
of steps on each arm in each piece, and the starting offsets. For the
ordered model use just the lengths and offsets. There are at most
$(2d)^{O(1+Bz/l)}$ records. In any geometrically feasible record the
pieces use specified disjoint sets of signs. Drop the constraints on
program states and successive offsets. The resulting
events are independent, and a piece of length $v$ succeeds with
probability at most $C(L+l)^5e^{-I_{L+l}v}$ by Lemma~\ref{lem:finite}.
A union bound and conditioning on balance give
\[
 \exp\big(-I_{L+l}d+O((1+Bz/l)\ln(2d))\big).
\]
Now $I_{L+l}d=\rho d/L^2+O_{a,b}(l+1)$ by
Lemma~\ref{lem:scaling} or the one-arm cosine formula.
\end{proof}

\subsection{Optimizing the width}

\begin{proof}[Proof of the leading terms in Theorem~\ref{th:full}]
Write $\omega=\log W$ and $z=d^{1/3}$. Fix $0<a<b$, then
$B$ with $B\ln2/2>\rho/a^2+1$. In the range $az\le\omega\le bz$,
set $L=\ceil{\omega+12\log(2d)}$. Apply Lemma~\ref{lem:smallloss}
with upper endpoint $2b$. On the exceptional event use $R_f(A)\le1$.
Off that event Lemma~\ref{lem:cutscore} gives $R_f(A)\le d^{O(1)}2^{-Bz/2}$.
Since $d/L^2=d/\omega^2+O_a(\log d)$,
\begin{equation}\label{eq:average}
 \E_f R_f(A)\le
 2^{-\rho d/(\omega^2\ln2)+O_{a,b}(\sqrt{z\ln(2d)})}.
\end{equation}
Dividing by $W$ and writing $x=\omega/z$ leads to
\[
 c_\star=c(\rho)=\min_{x>0}\left(x+\frac{\rho}{x^2\ln 2}\right)
 =\frac32\left(\frac{2\rho}{\ln 2}\right)^{1/3}.
\]
Choose $a$ so small that $\rho/(a^2\ln2)>c(\rho)+1$. For $\omega<az$
apply~\eqref{eq:average} with width bound $2^{az}$ and use $W\ge1$.
Choose $b>c(\rho)+1$ and for $\omega>bz$ just use $1/W$.
Hence every summand satisfies
$\E_f R_f(A)\le W\,2^{-c(\rho)z+O(\sqrt{z\ln(2d)})}$.
For a full-rank sum, $1\le\sum_j\E_f R_f(A_j)$ by rank subadditivity.
This proves
\[
 \log T\ge c(\rho)d^{1/3}-O(d^{1/6}\sqrt{\ln(2d)}).
\]
Together with~\eqref{eq:coverupper} this proves the leading terms for
vertices, edges and total width. The strict comparison follows from
Proposition~\ref{prop:strict}. We sharpen the ordered error term below. The rank inequalities used here also
hold on a fixed-format closure. For example, for each coloring one
may bound the rank of the sum by the sum of the format-dependent
bounds of Lemma~\ref{lem:cutscore} and the trivial bounds on the
exceptional formats, before taking the closure.
\end{proof}

\begin{corollary}\label{cor:terms}
Over an infinite field, fix $x>0$ and cap each width at $2^{x d^{1/3}}$.
Let $t_\star(x)$ be the least number of summands giving full rank in model $\star$. Then
\[
 \log t_\star(x)=\left(\frac{\rho}{x^2\ln2}+o(1)\right)d^{1/3}
\]
where $\rho=\rho_\star$.
\end{corollary}
\begin{proof}
Use the cap as $W$ in~\eqref{eq:average}. For the upper bound take
$k=\floor{x d^{1/3}-4\log(2d)}$ in Proposition~\ref{prop:cover}.
The subtraction accommodates all interval vertices and stack states.
\end{proof}

\subsection{A sharper remainder for ordered sums}

For a fixed order the sign sequence is the same on every path.
Take $L=\max(1,\ceil{\log W})$. Cut the program at the optimal switches
in~\eqref{eq:score}. Each cut costs at most $W$ choices. The product
rank calculation gives $R_f(A)\le2^{-\mathcal D_L/2}\le2^{-H_d/2}$.
Under independent signs the recursion of Lemma~\ref{lem:clip} gives
$\E 2^{-H_d/2}=(Q^d\mathbf 1)_0$, where $Q$ is $K_L$ with diagonal
entries $\beta/2$ added at the two endpoints, $\beta=2^{-1/2}$.
Set $\theta=\pi/(2(L+4))$ and $v_i=\cos(i\theta)$.
Then $Qv\le\cos\theta\,v$, since at the endpoints
\[
 \frac{\cos((L+1)\theta)}{\cos(L\theta)}
 =\frac{\sin(3\theta)}{\sin(4\theta)}\ge\frac34>\beta .
\]
As $\min_i v_i\gtrsim1/(L+4)$, conditioning on balance gives
\[
 \E_f R_f(A)\le C\sqrt d(L+4)
 \exp\left(-\frac{\pi^2d}{8(L+4)^2}\right).
\]
For $W\le2^d$ divide by $W$ and minimize as in
Section~\ref{sec:average}, losing only $O(\log d)$ in the exponent.
For larger widths use $1/W$. With~\eqref{eq:coverupper} this proves
\begin{equation}\label{eq:ordexact}
 \log S_{\ord}(d)=c(\pi^2/8)d^{1/3}+O(\log d).
\end{equation}

\subsection{Larger alphabets}

\begin{corollary}\label{cor:q}
Let $q\ge2$ and $w=\log q$. Denote by $S_\star(d,q)$ the minimum
size in model $\star$ for a set-multilinear polynomial on $d$ blocks
of $q$ variables with rank $q^{d/2}$ across every equipartition.
Over infinite fields both models satisfy
\begin{equation}\label{eq:q}
 \log S_\star(d,q)=\Theta\left(\max\{w,(dw^2)^{1/3}\}\right).
\end{equation}
For fixed $q$, the leading terms of Theorem~\ref{th:full} hold with
$d^{1/3}$ replaced by $(dw^2)^{1/3}$.
\end{corollary}
\begin{proof}
Push a letter $a\in[q]$ and output variable $a$ of the new
block, or pop and output the variable indexed by the stored letter.
The matching factors become inner products. Each original vertex and
edge costs $O(q^k)$ states and transitions respectively. In
Proposition~\ref{prop:rough} the upper bound becomes
$kw+O(d/k^2+\log d)$ and the first-visit lower bound becomes
$s\ge q^{k+1}$ when no good chain exists. Take
$k=\max(1,\ceil{(d/w)^{1/3}})$. Also the first layer of the sum
has at least $q$ vertices, since each first-layer vertex gives rank
at most $q^{d/2-1}$ at any balanced cut.
For fixed $q$, in Lemma~\ref{lem:cutscore} take
$L=\ceil{\log_q W+12\log(2d)}$ and replace $2^{-D/2}$ by $q^{-D/2}$.
The walk estimates are unchanged, and the minimization is that of
$wk+I_kd/\ln2$.
\end{proof}

\section{Simulating a prescribed ABP}\label{sec:sim}

We now fix the source polynomial. Both parts use two descriptions of
the possible orders. For upper bounds we record the sets read at
selected layers. For lower bounds we count orders whose paths cross
few components of a given tree partition.

\subsection{Grouping layers}

\begin{proposition}[Grouping consecutive layers]\label{prop:group}
Let $s$ be the size of a set-multilinear ABP and put
$b=\min(d,\ceil{\log(2s)})$. For $1\le l\le d$ there is an ordered
sum satisfying
\begin{equation}\label{eq:group}
 W\le s n^{\floor{l/2}},\qquad
 t\le s^{\ceil{d/l}-1}.
\end{equation}
For $l\le b$ there is also such a sum with
$t\le (C_0b/l)^d$ for an absolute $C_0$.
Both constructions preserve nonnegativity.
\end{proposition}
\begin{proof}
Cut the layers into segments of length $l$, with a possibly shorter
last segment. Record the set of blocks read at each internal boundary.
There are at most $s$ choices per boundary. For each record keep the
vertices with the prescribed labels there. Adjacent labels determine
the set of blocks of the intervening segment.

For a segment of length $v$, form the coefficient array of its path
sum with two additional indices for the incoming and outgoing states.
Read the blocks in increasing order. Store the incoming state and
the first $\floor{v/2}$ variable indices. At the next step guess
the outgoing state and the remaining indices, using the corresponding
array entry as the coefficient of the current variable. Check and
discard the guessed indices in subsequent layers. This uses width
at most $s n^{\floor{v/2}}$. Adjacent segments share the boundary
state. Each original path has exactly one record.

For the second count, first cut into segments of length $b$. If $b=d$
there is no internal boundary. Otherwise the number of records is at most
$s^{d/b}\le 2^d$. Refine each segment into pieces of length at most $l$.
Specifying the piece of each block within its segment costs at most
$\ceil{b/l}^d$ choices. Use the same construction on these pieces.
All entries are sums of original path coefficients.
\end{proof}

For a general ABP with affine labels, one can retain the set-multilinear
part with $d!$ ordered programs of width at most $s$
\cite{BDS}. Indeed, let $C(u,v)$ be the sum of constant path products
from $u$ to $v$, including the empty path. For the next block $i$ use
the transition $\sum_{e:a\to v} C(u,a)L_{e,i}$ from $u$ to $v$,
where $L_{e,i}$ is the part of the edge label linear in $X_i$.
Finish with the constant paths to the sink. The selected linear terms
of a path determine a unique permutation.

For $s\le(nd)^A$, $h\le d\le n^C$, Proposition~\ref{prop:group} gives
\begin{equation}\label{eq:uppers}
 \log T\le
 \begin{cases}
 d\log(h^2/d)+O_{A,C}(d), & h\le d\le h^2,\\
 O_{A,C}(h\sqrt d),& d\ge h^2 .
 \end{cases}
\end{equation}
In the first range take $l=\min(b,\ceil{d/h})$ in the second count.
In the second range take $l=\ceil{\sqrt d}$ in~\eqref{eq:group}.
More generally, take $l$ of order $\sqrt{d\log(2s)/h}$ in
\eqref{eq:group}, rounding up, or read the whole coefficient array
directly if this exceeds $d$. Together with the direct bound this gives
$\log T=O(\min\{dh,\sqrt{dh\log(2s)}\})$ whenever
$\log(2s)\ge h/d$. For smaller $s$ one can take $l=1$,
giving $\log T\le d\log(2s)\le\sqrt{dh\log(2s)}$.

\subsection{Equalities and coordinate restrictions}
For a graph on blocks, assign a separate index to each edge end and
group the indices at the same vertex. The graph tensor is the product
of $\eqwire{q}$ over all edges. Its flattening along a cut crossed by
$b$ edges has rank $q^b$ and all its positive singular values are equal.
The crossing edges give an identity matrix and the other edges give
fixed vectors on the two sides.
In particular, if $Z$ has rank at most $R$ on this cut, its squared
correlation with the graph tensor is at most $\min(1,R/q^b)$.
This follows by projecting onto the column space of $Z$.

We will have $M$ records $\xi$, each selecting a Cartesian product of
coordinate sets, called a box. The boxes are pairwise disjoint and
the target $Y$ is supported on their union. Its restrictions $Y_\xi$
have the same norm. For every $X$,
\begin{equation}\label{eq:boxes}
 \gamma(X,Y)^2\le M^{-1}\sum_\xi\gamma(X_\xi,Y_\xi)^2 .
\end{equation}
This follows by Cauchy--Schwarz and $\sum_\xi\norm{X_\xi}_F^2\le\norm X_F^2$.
The restrictions are local linear maps. For exact computation every
box must be correct, and for border computation restriction preserves
membership in the corresponding closure.

\subsection{Paths with position indices}\label{sec:path}

Choose $2\le b\le\min(d,\floor h)$ and partition $[d]$ into
$g=\ceil{d/b}$ consecutive groups of sizes differing by at most one.
Let $q\ge2$ satisfy $bq^2\le n$, with $w=\log q=\Theta(h)$.
For a group $V$ put $v=|V|$. Define
\begin{equation}\label{eq:path}
 P_b=\prod_{V}
 \left(\ \sum_{\sigma:[v]\overset{\sim}{\to} V}
 \sum_{x_1,\ldots,x_{v-1}\in[q]}
 \prod_{i=1}^v X_{\sigma(i),i,x_{i-1},x_i}\right),
 \qquad x_0=x_v=1 .
\end{equation}
The first subscript specifies the block. The second specifies its
position on the path. Within a group a state stores the set already
read and the last letter. It chooses an unread block and a new letter.
Concatenating the groups gives a nonnegative ABP with $O(d2^b q^2)$
vertices and edges. Thus $P_b$ is explicit and has polynomial size.

Fixing all position indices and the two boundary letters in each group
gives
\[
 M=\prod_V |V|!,\qquad \log M=d\log b-O(d)
\]
disjoint boxes, one per tuple of orders. Each box is a product of
$d-g$ equalities and has squared norm $q^{d-g}$. The estimate follows from $(v/e)^v\le v!\le v^v$ and
$b/3\le |V|\le b$. Reading each tuple in its own order gives $T\le Mq$.
We call the tuple of orders a path record. Its directed paths are
determined by their successors, with one terminal block per group.

\subsection{Tree partitions and successor counts}\label{sec:partition}

Consider a reduced tree on $D$ blocks. Cut some internal edges.
For each component $U$ let $l_U$ count its blocks and $p_U$ its
incident cut edges. Fix a root at a leaf and a deterministic
bottom-up traversal. At scale $L$ count unassigned blocks from
the children and the current vertex. At each nonroot vertex cut
its parent edge and reset the count when it reaches $L$. Each cut
removes at least $L$ blocks. There are at most two children and one
block at a vertex. Consequently,
\begin{equation}\label{eq:partition}
  l_U\le 2L,\qquad \sum_U p_U\le 2D/L .
\end{equation}

\begin{lemma}[Successor encoding]\label{lem:encode}
Fix a tree on the $d$ blocks of~\eqref{eq:path}. For each path record
let $E_L$ be the number of path edges joining different components
at scale $L$. For dyadic $1\le L_0\le L_*$ the record can be encoded
in at most
\begin{equation}\label{eq:encode}
 d\log L_0+
 O\left(d+\sum_{L=L_0,2L_0,\ldots,L_*}E_L+
 E_{L_*}\log_+(2b/L_0)\right)
\end{equation}
bits, where $\log_+ x=\max(0,\log x)$.
\end{lemma}
\begin{proof}
Encode the successor of each block in increasing block order.
First indicate if the block is terminal. Otherwise test at scales
$L_0,2L_0,\ldots,L_*$ whether the successor is in the same component,
using one bit per test. On the first success at scale $2^i L_0$, give
its index in the component in at most $\log L_0+i+1$ bits. If every
test fails, give its index in the original group using at most
$\ceil{\log b}$ bits. The decoder knows all partitions, which need
not be nested. Each failure uses one bit and pays for one additional
index bit at a later scale. If the final test fails, at most
$1+\log_+(2b/L_0)$ further bits are needed beyond the initial
$\log L_0$ bits. For $L_*\ge b$, the earlier failures alone cover
the extra index length, so the final term in~\eqref{eq:encode}
can then be omitted. There are at most $E_L$ failures at each scale.
The code is self-delimiting and recovers every successor.
\end{proof}

\subsection{The width of one program}\label{sec:one}

Chatterjee et al.~\cite[Theorem~1.9]{CKSS} obtained a width lower
bound of $n^{\Omega(d)}$ for a single order. The next construction
gives the leading exponent simultaneously for all cuts.

\begin{proposition}\label{prop:one}
For $n,d\to\infty$, $d\le n^C$, there is an explicit polynomial-size
set-multilinear ABP over every field whose output has coefficients
in $\{0,1\}$ and whose
tensor satisfies, simultaneously for $S\subseteq[d]$,
\[
 \log_n\rank Y_{(S)}
 \ge \min(|S|,d-|S|)-O_C\left(\frac{d}{\sqrt{\min(d,h)}}+1\right).
\]
Thus the worst minimum width of a single ordered ABP is
$n^{(1/2-o(1))d}$ and that of a single tree is $n^{(1/3-o(1))d}$,
also for border computation.
\end{proposition}
\begin{proof}
Reserve $s_0=\ceil{2\log(2d)/h}+1=O_C(1)$ choice blocks.
Embed the remaining $D=d-s_0$ data points in a binary extension field
of size $D\le P<2D$. Use different basis strings for its invertible
affine maps. Partition the field in a fixed order into buckets of
size $b=\floor{\min(h,D)}$, with a possibly shorter last bucket.
Assign points by their affine images, omitting dummy points.
Within each nonempty bucket sum over all orders, recording the time
index as in~\eqref{eq:path}. Pair successive positions $1,2$ then
$3,4$ and so on by equalities of size $q=\floor{n/b}$, using letter
one on a last unpaired position. Subset states and one letter suffice,
and the time and choice indices separate the boxes.

For a fixed cut, color the smaller data side positive, the others
negative and dummy points zero. Say there are $s$ positive points.
Under a uniform invertible affine map the sum $Z$ in a bucket of
capacity $l$ has nonpositive mean and variance at most $l$ by
two-point sampling without replacement. Thus $\E Z_+\le\sqrt l$.
Some map has total positive excess $O(D/\sqrt b)$. In each bucket
match as many unlike signs as possible. These matchings occur in
one box, with $s-\sum Z_+$ crossing edges. The rank there is at
least $q^{s-O(D/\sqrt b)}$. Use
$\log_n q\ge1-O(\log(2b)/h)$ and
$s\ge\min(|S|,d-|S|)-s_0$.

Use the middle cut on a chain. In a tree, move towards any component
containing more than half the blocks until none exists. At the stopping
vertex the largest incident component contains between $(d-1)/3$
and $d/2$ blocks. This proves both lower bounds. For the upper bounds
use the whole-array construction on a chain, or divide the blocks
into three nearly equal groups and pass their full indices to a
central tensor along three binary trees.
\end{proof}

For fixed error and any fixed $\xi>0$ the respective exponents
$(1/2-\xi)d$ and $(1/3-\xi)d$ are attainable as lower bounds with
the polynomial degree of the source size depending on $\xi$ and
$\eps$. Use constant bucket capacity $b$ sufficiently large.
Take $q=2^{\floor h}\ge b$. In a bucket of length $l$ use the
normalized indicator of the evaluations of univariate polynomials
of degree less than $\floor{l/2}$ at distinct field points (only the
zero word if $l=1$). These tables can be enumerated in $n^{O(b)}$
size. For a cut with $j$ points on one side the positive spectrum
is flat of rank $q^{\min(j,l-j)}$, since the smaller side has equally
many extensions per word and the larger determines the polynomial.
Weight the normalized bucket products equally over the affine maps.
For each fixed cut, except on at most $\lambda/2$ of the choices,
the positive excess is $O(D/(\lambda\sqrt b))$ by Markov's inequality.
By~\eqref{eq:boxes} and matrix truncation the width is at least
$(\lambda/2)q^{s-O(D/(\lambda\sqrt b))}$. Choose $b$ before letting
$n,d$ tend to infinity.

\section{Matchings selected by short strings}\label{sec:matching}

The path example can be read group by group in one order with
width $n^{O(h)}$. We now allow a group to have many more than $h$
blocks while keeping its source size polynomial.

Use $g$ groups of $m$ data blocks each, $m$ even, and let $N=gm$.
In each group additional blocks encode a choice of a perfect matching.
A record $\xi$ includes all choices. Put $w=\floor h$, $q=2^w$, and set
\begin{equation}\label{eq:matching}
 Y=\sum_\xi e_\xi\otimes
 \bigotimes_{\{i,j\}\in M_\xi}
 \left(\sum_{x=1}^q e_x^{(i)}\otimes e_x^{(j)}\right),
\end{equation}
where $e_\xi$ is the product of the corresponding basis vectors on
the choice blocks and $M_\xi$ is the union of the matchings.
The factors are placed in block order. Even repeated matchings in
different records give disjoint boxes of squared norm $q^{N/2}$.
If each group uses $O(r)$ choice bits, they fit in $O(1+r/w)$ blocks.
Enumerate the choices within a group and read the matched pairs
consecutively, storing one letter. Join the branches before starting
the next group. The size is $2^{O(r)}\operatorname{poly}(n,d)$.
Use as many whole groups as fit and pad with fixed coordinates.
In each application we have $N=\Theta(d)$. Restricting the choice and
padding coordinates leaves a tree on the data blocks alone, with no
increase in width.

\subsection{A family of perfect matchings}

\begin{lemma}\label{lem:matching}
Let $m$ be the square of an even integer, $1\le r\le m$.
There is an explicit family of perfect matchings on $m$ vertices
indexed by $O(r)$ bits. Choose the indices uniformly and independently
in the $g$ groups. In any fixed partition whose parts meet each group
in at most $m/2$ vertices,
\[
 \Pr\{\text{fewer than }c_1N\text{ matching edges cross parts}\}
 \le 2^{-c_2 gr}
\]
for absolute $c_1,c_2>0$.
\end{lemma}
\begin{proof}
We first construct a constant-degree graph with edge expansion bounded
below, then sample a matching with only $O(r)$ random bits.

\step{Expansion} We use a variant of the Margulis construction
\cite[Section~8]{HLW}.
On $\Z_z^2$, $m=z^2$, take the undirected edges of the two unit
translations and the shears $(x,y)\mapsto(x+3y,y),(x,y+3x)$.
The degree is at most eight, counting multiplicities. Each set of
size at most $m/2$ has at least a constant times its size in outgoing edges.

Indeed, otherwise take a sequence of nonempty sets $U$ with boundary
$o(|U|)$. Normalize $\ind_U-|U|/m$ to have counting $\ell_2$ norm one.
Before normalization its squared norm is at least $|U|/2$. Thus each
generator and its inverse moves the unit vector by $o(1)$ in $\ell_2$.
The squared moduli of its unitary Fourier coefficients give a probability
measure $\mu$ on nonzero frequencies. The two translation estimates
say that the means of $|e^{2\pi i p/z}-1|^2$ and
$|e^{2\pi i q'/z}-1|^2$ tend to zero at frequency $(p,q')$.
Using centered representatives, the square
$D=\{\max(|p|,|q'|)<z/10\}$ has mass $1-o(1)$.
The transposed shears and their inverses preserve $\mu$ up to $o(1)$
in total variation, by Cauchy--Schwarz applied to the difference of
squared moduli. Let $A=\{|p|\ge|q'|\}$ on the nonzero frequencies.
The two images of $A\cap D$ under $(p,q')\mapsto(p,q'\pm3p)$ are
disjoint subsets of $A^c$. There is no wraparound and the slopes lie
in $[2,4]$ and $[-4,-2]$. Interchanging coordinates gives two disjoint
images of $A^c\cap D$ in $A$. Consequently
$2\mu(A)\le\mu(A^c)+o(1)$ and $2\mu(A^c)\le\mu(A)+o(1)$, a contradiction.
Removing loops and merging parallel edges loses at most a constant factor.

\step{Sampling} Greedily color this simple graph with nine colors. Split each color
class into batches of size at most $\ceil{m/r}$, using at most $r+9$
batches in all. Number the neighbors of each vertex injectively from
one to eight. Each batch independently chooses one of the eight numbers.
Each vertex points to the indicated neighbor, if present.
Keep edges whose ends point to each other and pair the remaining
vertices in numerical order. Adjacent vertices belong to different
batches, so each original edge is kept by mutual choice with probability
$1/64$. Applying expansion to the intersections of parts with each group
gives $\Omega(N)$ crossing edges before the random choice.

\step{Concentration} We use the bounded differences estimate in the form
$\Pr(F\le\E F-v)\le\exp(-v^2/(2\sum_i c_i^2))$ if changing independent
input $i$ changes $F$ by at most $c_i$. The martingale of conditional
expectations has centered increments of absolute value at most $c_i$,
hence conditional exponential moments at most
$\cosh(\theta c_i)\le\exp(\theta^2c_i^2/2)$. Iteration and optimization
give the estimate. Count only crossing edges kept by mutual choice.
Changing a batch affects at most $2\ceil{m/r}$ of them, so
$\sum_i c_i^2=O(gm^2/r)$. Their mean is $\Omega(N)$, proving the claim.
\end{proof}

\subsection{Imbalance across tree components}

For a graph of maximum degree two assign opposite unit vectors to the
ends of each edge. Let $a_i$ be the sum of the vectors at block $i$,
and $A_U=\sum_{i\in U}a_i$ for each component of a tree partition.
For a summand of width $W_j$ put $\kappa_j=\log_q W_j$, where $q$
is the edge alphabet size. In this section $w=\log q$.

\begin{lemma}[A common flattening]\label{lem:rank}
In one dimension, use the positive ends as row indices and the negative
ends as column indices. For an edge set $E$ the target is a permutation
matrix of order $q^{|E|}$. In any tree partition the rank of summand
$j$, divided by that order, is at most
\begin{equation}\label{eq:rank1}
 2^{-(w/2)(\sum_U|A_U|-\kappa_j\sum_U p_U)}.
\end{equation}
\end{lemma}
\begin{proof}
Fix the cut indices in at most $W_j^{\sum p_U/2}$ ways. A component
with $r_U$ row and $c_U$ column ends has rank at most
$q^{\min(r_U,c_U)}$, where $|r_U-c_U|=|A_U|$. Multiply over the
components and sum over the cut indices.
\end{proof}

For this rank bound we need random signs. The vector version below
also gives the factor $p$ in the deviation exponent used in
\partref{part:two}.

\begin{lemma}\label{lem:axes}
Suppose the parts have size at most $2L$ and at least $c_1 N$ edges
of a fixed matching cross parts. For $1\le p\le L$ independently choose
at one end of each edge a uniform vector in
$\{\pm e_i:1\le i\le p\}$ and put its negative at the other end. Then
\[
 \Pr\left(\sum_U\norm{A_U}<c_3 N/\sqrt L\right)\le 2^{-c_4 Np/L}.
\]
\end{lemma}
\begin{proof}
Bound the sum of Euclidean norms below by
$F=p^{-1/2}\sum_U\norm{A_U}_1$.
In a part incident to $b$ crossing edges, one coordinate $Z$ has
$\E Z^2=\mu=b/p$ and $\E Z^4\le\mu+3\mu^2$. Interpolation gives
$\E|Z|\ge\mu/\sqrt{1+3\mu}$. This part contributes at least
$b/\sqrt{p+3b}\gtrsim b/\sqrt L$ to $\E F$. Changing one edge
changes $F$ by at most $4/\sqrt p$. Apply the preceding bounded
differences estimate.
\end{proof}

\begin{theorem}[Tree sums]\label{th:basic}
Let $m$ be the square of the smallest even integer at least $2\sqrt L$.
Use Lemma~\ref{lem:matching} in~\eqref{eq:matching}.
If $\log_q W\le c\sqrt L$ for a sufficiently small absolute $c$, a sum
$X$ of $t$ tree networks satisfies
\begin{equation}\label{eq:highbasic}
 \gamma(X,Y)^2\le t\left(2^{-\Omega(Nr/L)}
 +2^{-\Omega(N/L)}+2^{-\Omega(wN/\sqrt L)}\right).
\end{equation}
For exact or border computation the inequality holds with left side one.
In particular, for $d\ge h\ge1$ there is a polynomial-size source
requiring $\log T=\Omega((dh^2)^{1/3})$, even at fixed relative error.
\end{theorem}
\begin{proof}
Partition the restricted tree of each summand at scale $L$.
The partitions depend only on the formats. Choose the record and then
a common assignment of independent signs to the pairs.
Lemmas~\ref{lem:matching} and~\ref{lem:axes} with $p=1$ bound the failure
probabilities for each tree by the first two terms in parentheses.
If none fails, $\sum_U|A_U|\gtrsim N/\sqrt L$ on every tree.
Equations~\eqref{eq:partition} and~\eqref{eq:rank1} then give the third
term as a bound on each normalized rank. Sum the ranks, take a union
bound on failures, and average using~\eqref{eq:boxes}. In the exact and
border cases a right side less than one gives a record and flattening
that exclude the whole format.

Take $r=1$, $L\asymp(d/h)^{2/3}$, rounded to a positive integer.
Then $m=O(L)=o(d)$, there are $O(1)$ choice bits per group, and
$N=\Theta(d)$. Either $\log W\gtrsim h\sqrt L$ or
$\log t\gtrsim d/L$ by~\eqref{eq:highbasic}. The two bounds have the
same order.
\end{proof}

\section{Interval sums for an explicit small source}\label{sec:affine}

For interval programs an admissible chain may depend on the signs.
We keep the representation~\eqref{eq:matching}, but use affine
permutations. The signs on the two ends of any pair are opposite.
If the two arms encounter the pairs in the same order, they can keep
discrepancy at most one. Our proof bounds the number of pairs wholly
contained in short segments of a chain.

\subsection{The construction and its parameters}

Choose a sufficiently large absolute integer $R$, then $C_R$ large in
terms of $R$, then $k_0$ large in terms of both. For an integer
$k\ge k_0$, take $d\ge C k^2$ with $C$ a sufficiently large absolute
constant chosen last. Put
\[
 H=R^4 k^2,\qquad C_R H\le m<2C_RH,\qquad m\text{ a power of two}.
\]
Each group now has \emph{two} rows of $m$ data blocks, indexed by
$\mathbb F_m$. Use $2\log m$ binary choice blocks to select
$a,b\in\mathbb F_m$. Match $x$ in the first row with
$\widehat a x+b$ in the second, where $\widehat a=a$ for $a\ne0$
and $\widehat 0=1$. Use the original pair $(a,b)$ as the choice
indices in~\eqref{eq:matching}. Take $g$ whole groups, $N=2mg$ data
blocks, and $J=\floor{N/H}$. With $C$ sufficiently large, $N=\Theta(d)$
and $J\ge N/(2H)$. Enumerating $m^2$ choices per group gives a
polynomial-size nonnegative ABP. A representation of $\mathbb F_m$
can be found in time polynomial in $m$ by trial division of binary
polynomials of degree $\log m$.

Draw the records uniformly. Give each pair an independent fair sign
at its first end and the opposite sign at the other. On a chain in a
fixed cyclic order of the data, divide the reading sequence into $J$
successive segments of length $H$, ignoring any remainder. The range
of a segment is the maximum minus the minimum of its partial sums
including the initial zero.

\subsection{Discrepancy on all interval chains}

\begin{lemma}\label{lem:dependent}
For any fixed cyclic order, except with probability $C_1 N e^{-c_1J}$,
every interval chain has at least $J/4$ segments of range greater
than $k$.
\end{lemma}
\begin{proof}
We round the endpoints of both arms at each time boundary. This
leaves only exponentially many choices in $J$ with a base independent
of $k$. We then discard segments containing too many complete pairs
and compare the other segments with independent walks.

Two elementary estimates will be useful. For independent fair signs,
allowing prescribed zero increments, the probability of an absolute
partial sum at least $v$ by time $s$ is at most $2e^{-v^2/(2s)}$.
Stop the exponential martingale in each direction, using
$\ln\cosh\theta\le\theta^2/2$ (omit zero steps). Also, if independent
variables determine events $E_i$, with each variable used by at most
two events, then
\begin{equation}\label{eq:readtwo}
 \Pr\left(\bigcap_i E_i\right)\le\prod_i\Pr(E_i)^{1/2}.
\end{equation}
Integrate the product of indicators one variable at a time. Apply
Cauchy--Schwarz to the two factors using that variable, pairing a
single factor with one when necessary. Each affected factor is replaced
by its root mean square in that variable, giving~\eqref{eq:readtwo}.

\paragraph{Rounding the endpoints.}
Fix the initial gap. Subdivide the distances on each arm into cells
of $k^2$ steps. In each time segment retain on each arm just the
whole cells contained in its part of the segment. Call their union
$U_i$ for segment $i$. The total length retained is between
$H-4k^2$ and $H$. The discarded portions consist of at most four
subintervals of cells. At each time boundary record, on both arms,
the quotient of the distance by $k^2$ rounded down and whether the
distance is a multiple of $k^2$. Each quotient increases by at most
$R^4+1$. Hence at most $(C_2 R^8)^J$ records determine the sets
$U_i$ with their two arm orders. We use only feasible records, so
these sets are disjoint.

We first show that for every chain from this gap at most $J/16$
segments contain a discarded portion of range exceeding $Rk$, with
failure probability at most $4e^{-cR^2J}$. Condition on the matching.
Split the signs into two sequences, one with zeros on the second row
of each group and one with zeros on the first. Within either sequence
the nonzero steps are independent. In each cell of one arm for one
sequence, start at its initial position and mark the next displacement
of absolute value at least $Rk/8$ from the last marked position,
repeating to the end of the cell. For the count $Z$ of marks,
\[
 \Pr(Z\ge j)\le (2e^{-R^2/128})^j
\]
by the maximal bound on the remaining steps after each mark.
An interval of range exceeding $Rk/2$ must contain a mark, counting
times in a left-open, right-closed interval. Otherwise the range is
at most $2\ceil{Rk/8}$. Thus a discarded portion of range exceeding
$Rk$ contains a mark in one of the two sequences by the triangle
inequality for the range.

For a fixed arm and sequence the counts in different cells are
independent. There are at most $3R^4J$ cells, including a possible
last incomplete cell. The tail bound gives
$\E e^{R^2 Z/512}\le1+C_3e^{-cR^2}$.
The exponential Markov inequality bounds the probability of more than $J/64$ marks
by $e^{-c'R^2J}$ for large $R$. Sum over the four choices of arm and
sequence. The discarded portions on each arm are disjoint in time,
so this estimate holds simultaneously for all chains from the gap.

For a segment of range at most $k$ whose discarded portions each
have range at most $Rk$, delete those portions from its interleaving.
The change at any partial sum is bounded by $4Rk$.
Thus the two retained strings have some interleaving with absolute
partial sums at most $5Rk$. Call this event $E_i$.

\paragraph{Pairs internal to the retained sets.}
Fix a rounded record and let $\delta=R^{-6}$. Color all members of
$U_i$ with color $i$, leaving the remaining blocks uncolored.
In one group let $Z_0$ count matches of equal, defined colors.
First choose the multiplier uniformly among nonzero elements.
The images of two distinct elements are uniform without replacement.
Each left point has at most $H$ allowed images, so $\E Z_0\le H$
and $\Var Z_0\le 2m$. Indeed, if the hit probabilities are $p_i$,
each off-diagonal covariance is at most $p_i p_j/(m-1)$, whose
sum over ordered distinct pairs is at most $m$. Restoring the
choice rule for zero at most doubles any event probability.

Choose $C_R$ so large that $H\le\delta m/256$. Chebyshev gives
$\Pr(Z_0>\delta m/128)\le C_4/(\delta^2m)$.
If more than $J/8$ sets each have more than $\delta H$ internal
pairs, the total is greater than $\delta HJ/8\ge\delta gm/8$.
At least $\delta g/16$ groups must then exceed the group threshold.
Independence gives the bound
\[
 2^g\big(C_4/(\delta^2 m)\big)^{\delta g/16}.
\]
As $J\le4C_Rg$, after fixing $R,C_R$ we can take $k_0$ large
enough to make this at most $(C_2 R^8)^{-2J}e^{-J}$.

\paragraph{Decoupling inside a segment.}
Condition on a matching for which at most $J/8$ sets are exceptional
in the preceding estimate. For one nonexceptional $U_i$, replace the
sign at one end of each internal pair by a fresh fair sign. All signs
in that set are now independent. On each arm the difference of partial
sums consists of at most $\delta H$ independent centered increments
bounded by two. The probability that either difference exceeds $Rk$
in absolute value is at most
$4\exp(-cR^2 k^2/(\delta H))\le4e^{-cR^4}$.
Otherwise $E_i$ implies that the independent strings can be interleaved
within $7Rk$. Lemma~\ref{lem:walk}, applied after negating one arm,
bounds the original marginal probability of $E_i$ by
\[
 C_5\exp\big(-c(H-4k^2)/(7Rk)^2\big)+4e^{-cR^4}
 \le C_6 e^{-c'R^2}.
\]
In the original events each independent pair sign occurs in at most
two sets. By~\eqref{eq:readtwo} the probability of success on at least
$J/2$ nonexceptional sets is at most
$2^J(C_6 e^{-c'R^2})^{J/4}$. We take $R$ large enough for this to
absorb the count $(C_2 R^8)^J$.

If fewer than $J/4$ segments have range exceeding $k$, then after
discarding the at most $J/16$ segments with bad boundary portions
and $J/8$ with too many internal pairs, at least $J/2$ events $E_i$
hold on nonexceptional sets. For each gap the boundary estimate was simultaneous.
Sum the other two estimates over the rounded records, then sum
over the $N$ possible gaps.
\end{proof}

\subsection{Rank after restriction}

\begin{proof}[Proof of Theorem~\ref{th:interval}]
Fix the formats of the $t$ programs. Restrict the choice and padding
blocks to a record. The resulting scalar transitions between consecutive
data blocks can be summed as in Section~\ref{sec:sim}, keeping the
original vertex just after each data step. The new width is at most
$W'=(d+1)W$. Each remaining label is the intersection of an old
interval with the data, hence an interval in the induced order.
This order is fixed before the choice of matching or signs.

Except with probability $C_1Nt e^{-c_1J}$, Lemma~\ref{lem:dependent}
holds for all these orders. For each path record its states at time
boundaries and, within each full segment, the first vertex at which
the absolute sign sum relative to the start of that segment exceeds
$k/2$. Record a null symbol if none exists. The starting state and
current state determine this relative sum. The first-visit condition
only constrains the subpath ending at the recorded vertex. The null
condition constrains the entire segment. Thus all legal local choices
for a fixed record concatenate freely and uniquely. Including the tail
there are at most $(2(d+1)W')^{2J+2}$ records.

A segment of range greater than $k$ must have a first visit as above.
Consequently the sum of absolute imbalances of all resulting pieces
is at least $Jk/8$. A piece of length $v$ and imbalance $z$ contributes
rank at most $q^{(v-|z|)/2}$ in the sign flattening. With $w=\floor h$,
each program has rank divided by the target order $q^{N/2}$ at most
\[
 (2(d+1)W')^{2J+2}q^{-Jk/16}\le 2^{-cwJk}
 \quad\text{if}\quad \log((d+1)W)<c' w k
\]
for sufficiently small $c'>0$.
The target is a permutation matrix on every box in this flattening.
Thus, under the width condition, summing ranks and using~\eqref{eq:boxes}
gives
\begin{equation}\label{eq:intervalcorr}
 \gamma^2\le C_1 Nt e^{-c_1J}+t2^{-cwJk}.
\end{equation}
For exact or border computation take the left side to be one, by
the fixed-format minor argument.
Choose $k\asymp\max(k_0,(d/w)^{1/3})$. For large $d$ we have
$d\ge C k^2$ and $\min(wk,d/k^2)\gtrsim(dh^2)^{1/3}\gg\log d$.
Failure of the width condition or~\eqref{eq:intervalcorr} gives
the claimed lower bound.
\end{proof}

\begin{corollary}\label{cor:hybrid}
Theorem~\ref{th:interval} allows an arbitrary mixture of interval ABPs
and tree tensor networks.
\end{corollary}
\begin{proof}
Use the same records and signs. For each tree use scale $L=k^2$.
Color by parts. In the variance argument above replace $H$ by $2L$
as the bound on each allowed image set. Except with probability
$e^{-\Omega(g)}$, at least a constant fraction of all pairs cross
parts. Indeed the probability that a group has more than $m/2$
internal pairs is $O(1/m)$, and at least half the groups must fail
to leave fewer than $gm/4$ crossing pairs. Apply Lemma~\ref{lem:axes}
with $p=1$ and Lemma~\ref{lem:rank}. For $\log W\le c w k$ the
normalized rank is at most $2^{-\Omega(wN/k)}$ outside an additional
event of probability $2^{-\Omega(N/k^2)}$. Now $g=\Theta(N/k^2)$.
A union bound over both types of summands suffices.
\end{proof}

\subsection{Approximation in total variation}

\begin{corollary}[Total variation]\label{cor:tv}
There are distributions on $d$ bits generated by polynomial-size
deterministic decomposable nonnegative circuits, with support recognized
by polynomial-size free binary decision diagrams, with the following
property. If a probability table $Q$ is a sum of tree or interval
terms at total variation distance at most a fixed $\eta<1$ from the
target, then $T\ge2^{\Omega_\eta(d^{1/3})}$. The terms may be complex
and have arbitrary norms.
\end{corollary}
\begin{proof}
Take $n=2$, $k\asymp d^{1/3}$ and normalize~\eqref{eq:matching}
by its total mass. The choice strings have disjoint supports and the
data pairs are independent conditional on them. Reading the choices
and then checking equalities pair by pair gives the decision diagram.
The products use disjoint variables and the sums have disjoint
supports, giving the stated circuit.

Suppose $T<2^{c d^{1/3}}$ for sufficiently small $c$.
The proof of Corollary~\ref{cor:hybrid} gives, outside a set of
records of probability $e^{-\Omega(d^{1/3})}$, some sign flattening
of the entire restricted $Q$ of rank $r_\xi$ at most
$D e^{-\Omega(d^{1/3})}$, $D=2^{N/2}$. Indeed a record with no
successful sign choice always fails in the joint experiment.

For a nonnegative matrix $Z$ of mass $b$ and rank $r$,
$(\sum_i\sqrt{Z_{ii}})^2\le rb$. Divide each nonzero row by its sum
$b_i$. The resulting matrix has spectral radius at most one and at
most $r$ nonzero eigenvalues counted with multiplicity, so
$\sum_{b_i>0} Z_{ii}/b_i\le r$. Apply Cauchy--Schwarz.
In each box permute columns to put the target on the diagonal.
If $p_\xi,b_\xi$ are the two box masses, then for the target $P$,
\[
 1-\TV(P,Q)\le \sum_x\sqrt{P(x)Q(x)}
 \le\sum_\xi\sqrt{p_\xi b_\xi r_\xi/D}
 \le\left(\sum_\xi p_\xi r_\xi/D\right)^{1/2}=o(1).
\]
Use $r_\xi=D$ on exceptional records. This contradicts $\eta<1$.
\end{proof}

\section{Ordering with bounded cancellation}\label{sec:cancellation}

For a real or complex decomposition $X=\sum_jX_j\ne0$, define
\[
 \mathcal B=\frac{\sum_j\norm{X_j}_F^2}{\norm X_F^2}.
\]
Nonnegative or pairwise orthogonal terms have $\mathcal B\le1$.
We bound $\mathcal B T$ for the path polynomial~\eqref{eq:path}
and for~\eqref{eq:matching} with the matching family of
Lemma~\ref{lem:matching}. Each estimate uses the alphabet $q$ of
its own construction and $w=\log q$.

\begin{theorem}\label{th:cancel}
For any sum of tree tensor networks,
\begin{align}
 \gamma(X,P_b)^2 &\le \mathcal B T\left(\frac{C(1+d/w)}{b}\right)^d ,
  \label{eq:cancelpath}\\
 \gamma(X,Y)^2 &\le \mathcal B T\left(2^{-c gr}+q^{-c'm}\right)
  \qquad\text{for \eqref{eq:matching} with Lemma~\ref{lem:matching}} .
  \label{eq:cancelmat}
\end{align}
\end{theorem}
\begin{proof}
For a fixed tree and record, let $c_\xi$ be the maximum number of
target edges crossing a cut induced by one tree edge. On that cut the
target has flat positive singular spectrum and rank $q^{c_\xi}$.
For a summand of width $W_j$ its squared correlation with the full
target is at most
$\E_\xi\min(1,W_j q^{-c_\xi})$ by~\eqref{eq:boxes} and matrix truncation.
If $\E_\xi q^{-c_\xi}\le\beta$ uniformly in the tree, the triangle
inequality and Cauchy--Schwarz give
$\gamma\le\sum_j\sqrt{\beta W_j}\norm{X_j}_F/\norm X_F\le\sqrt{\beta T\mathcal B}$.

For paths with $c_\xi\le k$, every scale-$L$ partition has
$E_L\le kd/L$, by counting the target edges using each severed tree
edge. Apply Lemma~\ref{lem:encode} starting at the
least power of two at least $1+k$ and doubling until the scale is
at least $b$. There are $O(d)$ failures in total. At the last scale a
group index costs at most as many bits as a component index. Thus
at most $[C(1+k)]^d$ records have $c_\xi\le k$. It follows that
\[
 \E q^{-c_\xi}\le (C/b)^d\sum_{k\ge0}2^{-wk}(1+k)^d
 \le [C'(1+d/w)/b]^d.
\]
For the last bound sum the geometric factor $2^{-wk/2}$ and maximize
$2^{-wk/2}(1+k)^d$ over real $k\ge0$.

For matchings cut the tree at scale $\floor{m/4}$. Except with
probability $2^{-\Omega(gr)}$, at least $c_1N$ matching edges cross
parts. One of the $O(N/m)$ severed tree edges separates
$\Omega(m)$ pairs. This proves~\eqref{eq:cancelmat}.
\end{proof}

\begin{corollary}\label{cor:positive}
For fixed $C>0$, sufficiently large $A$, and $d\le n^C$, the
worst-case cost of nonnegative ordered simulation of nonnegative
sources satisfies
\[
 \log\simp(n,d)=\begin{cases}
 \Theta(h+d\log d),&2\le d\le h,\\
 d\log(h^2/d)+O(d),& h\le d\le h^2,\\
 \Theta(h\sqrt d),&h^2\le d\le n^C .
 \end{cases}
\]
The middle expression is also $\Theta(d\log(1+h^2/d))$.
The same bounds hold for signed or complex simulations of the same
nonnegative sources under $\mathcal B\le B_0$ for any fixed $B_0\ge1$,
even at fixed relative error.
\end{corollary}
\begin{proof}
Use Proposition~\ref{prop:group} and the permutation upper bound,
which preserve nonnegativity. For the first two ranges take
$b=\min(d,\floor h)$ in~\eqref{eq:cancelpath}. For the first range
also use an $n$-letter equality on two blocks and pad the others,
giving $T\ge\lambda n$. In the third range take
$m\asymp\sqrt d$, $r\asymp h$ in~\eqref{eq:cancelmat}.
For bounded $h^2/d$ in the middle range use $m\asymp r\asymp h$
to obtain the additional $\Omega(d)$ bound.
\end{proof}

More generally, let $H=\log(nd)$ and $d\gtrsim Hh$. Taking
$m\asymp\sqrt{dH/h}$ and $r\asymp H$, $r\le m$, gives
$\log(\mathcal B T)=\Omega(\sqrt{dHh})$ for the matching example. The upper
bound after~\eqref{eq:uppers} matches this order for nonnegative
simulation. In particular for $n=2$ the answer in logarithmic scale
is $\Theta(\sqrt{d\log d})$. For an unrestricted sum the product
bound quantifies the necessary cancellation. Independent mean-one
multipliers of variance $\sigma^2$ on the summands increase expected
squared error by exactly $\sigma^2 \mathcal B\norm X_F^2$, by expansion.

\paperpart{Ordering bounds from tensor geometry}{part:two}

\section{Tensor prices and tree partitions}\label{sec:prices}

\partref{part:one} used the ranks of individual flattenings and, in
Theorem~\ref{th:cancel}, the norms of individual terms.
Here the target and the entire sum are compared at one placement of
the output indices. A summand may choose its own auxiliary sites.
This gives simultaneous constraints on all the cuts of one summand
even when different summands cancel.

\subsection{External theorems}

We use the following results of~\cite{ETG,PTG,ATG}. Theorem~\ref{fact:E}
gives the exact lower bounds in this part, with closedness used for
border complexity. The correlation and fixed-error bounds over
$\R$ and $\C$ also use Theorem~\ref{fact:C}.

\begin{fact}[Euclidean prices, {\cite[Theorems~1.1 and 5.3]{ETG},
\cite[Theorem~3.1]{PTG}}]\label{fact:E}
Over any field, place tensor indices at sites in a fixed finite-dimensional Euclidean
space. Write
$\Delta(S)=\sqrt{2\pi}\,\E\max_{x\in S}\ip{G}{x}$ for a standard Gaussian
$G$. There is a compatible price $H$ for all placements, additive on
tensor products, nonincreasing under local linear maps at each site,
and unchanged by unused sites. A shared label on a nonempty set $S$ is the tensor
$\sum_{i=1}^q\bigotimes_{s\in S}e_i$. Its price is $\Delta(S)\log q$. In particular, an equality between sites
$x,y$ has price $\norm{x-y}\log q$. For tensors with common output
sites $S$,
\[
 H\left(\sum_{j=1}^t X_j\right)
 \le\max_j H(X_j)+\Delta(S)\log t .
\]
The price of zero is $-\infty$. Over the algebraic closure and for
each fixed format and placement, the sets $\{X:H(X)\le a\}$ are
Zariski closed.
\end{fact}

\begin{fact}[Correlation with shared labels,
{\cite[Theorems~5.8 and 8.3]{ATG}}]\label{fact:C}
Let $Y$ be a product of independent shared labels at sites $S$ and
let $X$ have the same format over $\R$ or $\C$. If $\gamma=\gamma(X,Y)>0$,
then
\[
 H(Y)\le\sup_H H(X)+\Delta(S)\log(\gamma^{-2}).
\]
The supremum ranges over ordinary spectral systems on the entire
Euclidean space. The shared-label price and the rules above hold for
each system in the supremum.
\end{fact}

The modular spectral flat required by Theorem~8.3 of~\cite{ATG}
exists in every finite dimension by Theorem~5.8 of the same paper.
Only finite-dimensional Euclidean spaces occur here.\footnote{The \href{https://github.com/openai/math/blob/main/lean/docs/379.md}{companion
Lean scope report} for~\cite{ETG,PTG} describes the finite-dimensional
price construction and the mean-width identity on Euclidean charts.
The correlation estimate is cited separately from~\cite{ATG}.}
The upper bounds and the geometric limitation in Section~\ref{sec:limit}
are independent of both theorems.

\subsection{One summand at all scales}

Fix a coordinate box $\xi$ on which the target is a graph tensor
of maximum degree two with $D$ blocks and at least one edge. Use
the opposite unit vectors of Section~\ref{sec:matching} as the sites
for the two ends of each edge. Recall that $a_i$ is the sum of
vectors at block $i$ and $A_U$ their sum in a component $U$.
Write $w=\log q$, $\kappa_j=\log_q W_j$, and let $S$ be the set
of all output sites. The target price is $P_0=2|E|w$.
Labels with the same pair of sites can be combined on the Cartesian
product of their alphabets. Since the sites are unit vectors,
$\Delta(S)=O(\sqrt{\log(2|S|)})$ by the Gaussian exponential moment
bound.

For a partition $\calP$ obtained by cutting the tree of summand $j$,
let $l_U,p_U$ have the meanings in Section~\ref{sec:partition}.
Define
\begin{equation}\label{eq:gain}
 D_j=\max_{\calP}\sum_{U:l_U>0}
 \frac{(\norm{A_U}-\kappa_jp_U)_+^2}{4l_U},
 \qquad x_+=\max(x,0).
\end{equation}

\begin{lemma}[Simultaneous tree partitions]\label{lem:price}
In exact or border computation, $w\min_j D_j\le\Delta(S)\log t$.
Over $\R$ or $\C$ the squared correlation satisfies
\begin{equation}\label{eq:gammacost}
 \gamma(X_\xi,Y_\xi)^2\le
 \min\{1,t\,2^{-w\min_j D_j/\Delta(S)}\}.
\end{equation}
\end{lemma}
\begin{proof}
For each summand contract each component at a site $z_U$.
A local linear map can generate any local array from a scalar.
To send an index to its output site, contract with an equality
of the same dimension. The internal edges between components
cost at most $w\kappa_j\sum_U p_U\norm{z_U}$ by the triangle inequality.
For a unit vector $v$,
$\norm{v-z}\le1-\ip{v}{z}+\norm z^2/2$.
A physical index with two edge ends is identified with a pair of
$q$-valued indices at its generating site. The local tensor need not
factor across these indices. There are at most two ends per block.
Thus the excess over $P_0$,
divided by $w$, is at most
\[
 \sum_U\big(l_U\norm{z_U}^2-\ip{A_U}{z_U}+\kappa_jp_U\norm{z_U}\big).
\]
Use the origin for empty components and whenever $A_U=0$.
Otherwise take $z_U$ parallel to $A_U$ with length
$(\norm{A_U}-\kappa_j p_U)_+/(2l_U)$. The resulting excess bound
is the negative of the sum in~\eqref{eq:gain}.
For each summand maximize the saving over its partitions, leaving
the output sites unchanged. Its price is at most $P_0-wD_j$ in
every ordinary system. Remove the auxiliary sites and apply
Theorem~\ref{fact:E} to the sum, then Theorem~\ref{fact:C} for
correlation. A strict violation in the border case puts the entire
restricted format in a closed sublevel set excluding the target.
\end{proof}

Thus for each fixed record and placement there is one summand for
which the bound holds for every partition of its tree. The summand
may change with the placement. For the scale-$L$ partition,
Cauchy--Schwarz and~\eqref{eq:partition} give
\begin{equation}\label{eq:coarse}
 D_j\ge\frac1{4D}
 \left(\sum_U\norm{A_U}-2\kappa_jD/L\right)_+^2.
\end{equation}

\section{The factorial cost of ordering}\label{sec:factorial}

Return to the polynomial $P_b$ of~\eqref{eq:path}, with
$2\le b\le\min(d,\floor h)$, $bq^2\le n$, $w=\log q=\Theta(h)$
and $M=\prod_V |V|!$. We first count path records satisfying a given price bound on one tree. Near the degree
threshold a second estimate will recover the width factor $q$.

\subsection{Counting path records at several scales}

For each path record $\xi$, use a different orthogonal axis for
each edge. Then $\norm{A_U}^2=b_U$, the number of path edges leaving
the blocks of $U$. Indeed, internal contributions cancel and the
remaining vectors are orthogonal. A subscript $j$ in $D_j$ refers
to a fixed summand and we write $\kappa=\kappa_j$.

\begin{lemma}\label{lem:count}
Suppose $D_j\le R$ on a tuple of orders. The number $E_L$ of path
edges joining different components of the scale-$L$ partition satisfies
\begin{equation}\label{eq:EL}
 E_L\le 8LR+4\kappa d/\sqrt L .
\end{equation}
Let $L_0$ be the least power of two at least $(1+\kappa)^2$.
For any power of two $L_*\in[L_0,b]$, the number $N$ of such tuples
on this tree satisfies
\begin{equation}\label{eq:count}
 \log N\le d\log L_0+
 O\left(d+L_*R+
 (L_*R+\kappa d/\sqrt{L_*})\log(2b/L_0)\right).
\end{equation}
\end{lemma}
\begin{proof}
Put $\delta_U=(\sqrt{b_U}-\kappa p_U)_+$. Since $b_U\le 2l_U\le4L$,
\[
 \sum_U \delta_U^2\le8LR,\qquad
 b_U\le 2\delta_U^2+2\min(\kappa^2p_U^2,4L)
 \le 2\delta_U^2+4\kappa\sqrt L\,p_U .
\]
Now $\sum_U b_U=2E_L$ and $\sum_U p_U\le2d/L$, proving~\eqref{eq:EL}.
The truncation by $4L$ allows components incident to many cut edges.
Substitute~\eqref{eq:EL} into Lemma~\ref{lem:encode}.
The two geometric sums are $O(L_*R)$ and $O(\kappa d/\sqrt{L_0})=O(d)$,
respectively, giving~\eqref{eq:count}.
\end{proof}

\begin{proposition}[Width and number of path records]\label{prop:path}
For a sum $X$ of tree networks, set $\gamma=\gamma(X,P_b)$.
For exact and border lower bounds set $\gamma=1$.
\begin{enumerate}
\item Suppose $d\le n^C$. For any fixed $\delta>0$, if
$1+\max_j \kappa_j\le b^{1/4-\delta}$, then
\begin{equation}\label{eq:cap}
 \gamma^2 M\le \sum_j [C_1(1+\kappa_j)^2]^d .
\end{equation}
If $d\le h^{O(1)}$, the exponent $1/4-\delta$ may be replaced by
$1/2-\delta$.
\item Put $a=h/\sqrt{\log(2h)}$, $u=1+d/h$ and $x=b/u^2$.
For $d\le h^2$, if $b\le a$ or $x\ge\frac12\log(2h)$, then
\begin{equation}\label{eq:pathcorr}
 \gamma^2\le T(C_2/x)^d
\end{equation}
with no restriction on individual widths.
\end{enumerate}
\end{proposition}
\begin{proof}
Assume $\gamma>0$. At least $\gamma^2 M/2$ boxes have squared
correlation at least $\gamma^2/2$ by~\eqref{eq:boxes}. In the exact
and border cases use all $M$ boxes. On each such box
Lemma~\ref{lem:price} gives one summand with
\begin{equation}\label{eq:R}
 D_j\le R=C_3\frac{\sqrt{\log(2d)}}w\log(2t/\gamma^2).
\end{equation}
Constants may depend on the fixed bounds in the hypotheses.

\step{Bounded widths}
In (i) we can suppose $t/\gamma^2\le M$. Then
$R=O_C(d\log(2b)/\sqrt b)$.
Take $L_*\asymp L_0\log^2(2b)$ in~\eqref{eq:count}. This is at most
$b$ for large $b$, and $L_*R\log(2b)=O(d)$. The remaining error in
that formula is $O(d)$ as well. For $d\le h^{O(1)}$, use instead
$R=O(d\log(2b)\sqrt{\log(2h)}/h)$, which gives the stated improvement.
Bounded $b$ is absorbed in $C_1$. Summing the count over the terms proves (i).

\step{Arbitrary widths}
In (ii) take $x$ sufficiently large and $T/\gamma^2<x^d$, the other
cases being immediate. Since $W_j\le T$, we have $\kappa_j=O(u\log(2x))$ and
$R=O(d\log(2x)/a)$. For each term set $y=b/L_0$ and take $L_*$
the least power of two at least $L_0\log^2(2y)$. Then
$y\gtrsim x/\log^2(2x)$, so $L_*\le b$ for large $x$.
We have $\kappa_j\log(2y)/\sqrt{L_*}\le1$ and
\[
 \frac{L_*R\log(2y)}d
 \lesssim\frac ba\frac{\log^3(2y)}y\log(2x)
 \lesssim\frac ba\frac{\log^6(2x)}x=O(1).
\]
Indeed $\log^3(2y)/y$ is eventually decreasing and $b/a=O(\sqrt x)$
under either hypothesis. Thus~\eqref{eq:count} again gives at most
$[C(1+\kappa_j)^2]^d$ boxes for term $j$. Finally
\[
 2\log((1+\kappa)/u)-(w/d)\kappa\le O(1)\qquad(\kappa\ge0)
\]
by setting $z=\kappa/u$ and using $wu/d\gtrsim1$.
Hence that count is at most $(C'u^2)^d W_j$.
Sum over $j$ and use $M\ge(b/C'')^d$.
\end{proof}

\subsection{The width factor near the degree threshold}

At the threshold $d\asymp h/\log h$ the width $q$ of a path affects
the leading exponent. A displacement along a chain recovers this factor.

\begin{lemma}\label{lem:chain}
Suppose $d\le Ch$, $b=\min(d,\floor h)$ and $0<\eta\le1/2$.
For the orthogonal placement, if $\kappa_j\le1-\eta$ and $d\eta$ is
sufficiently large in terms of $C$, the price of the restricted
summand is at most $P_0-cwd\eta^3$.
\end{lemma}
\begin{proof}
Write $a_i=0$ at vertices without a block. Displacing each vertex to
$z_i$ gives, as in Lemma~\ref{lem:price}, a saving divided by $w$ of at
least
\begin{equation}\label{eq:disp}
 \sum_i\ip{a_i}{z_i}
 -\kappa_j\sum_{ii'\in E_{\rm tree}}\norm{z_i-z_{i'}}
 -\sum_{i\ {\rm with\ a\ block}}\norm{z_i}^2 .
\end{equation}
Reduce the tree as in Section~\ref{sec:models}. Put $L=\ceil{2/\eta}$.
\step{Reduction to segments}
There are $2g=O_C(1)$ endpoint blocks. If the tree has
$F\ge d/(100L)$ leaves, then $\Omega(d/L)$ leaves carry a
nonendpoint block and have $\norm{a_i}=\sqrt2$. Moving each such leaf
a small constant distance in its own direction gives a constant saving
per leaf.

Otherwise remove all leaves, vertices of degree three and endpoint
blocks. There were at most $F-2$ vertices of degree three. At least
$d-2F-2g$ blocks remain in at most $1+2(2F+2g)$ chains of vertices
of original degree two. Every such vertex carries a block.
Taking disjoint segments of $L-1$ vertices on each chain leaves fewer
than $L$ vertices unused per chain, so there are $\Omega(d/L)$ segments.

\step{Displacements on one segment}
On one segment, in tree order, let
\[
 G_i=\sum_{j'=1}^i a_{j'}\quad(0\le i<L),\qquad
 \bar G=L^{-1}\sum_{i=0}^{L-1}G_i,\qquad
 V=\sum_{i=0}^{L-1}\norm{G_i-\bar G}^2 .
\]
Every nonempty difference set between these prefixes omits all path
endpoints and thus cuts at least two path edges. Hence
$\norm{G_i-G_j}^2\ge2$ for $i\ne j$, and
\[
 V=L^{-1}\sum_{i<j}\norm{G_i-G_j}^2=L-1+E,\qquad E\ge0 .
\]
Use zero displacements at virtual endpoints $0,L$ and set
$z_i-z_{i+1}=\tau(G_i-\bar G)$ for $0\le i<L$.
Centering makes this consistent. Between two segments one can bound
the distance by going through zero. Summation by parts bounds the
first two terms of~\eqref{eq:disp} on this segment from below by
\[
 \tau(V-\kappa_j\sqrt{LV})\ge \tfrac{\tau}{2}(V-\kappa_j^2L)
 \ge\tfrac{\tau}{2}(E+1).
\]
Here $L(1-\kappa_j^2)\ge2$. For $0<s<L$ put
$\alpha_i=\ind_{\{i<s\}}-s/L$. Since $\sum_i\alpha_i=0$,
\[
 \norm{z_s}^2/\tau^2
 =-\sum_{i<j}\alpha_i\alpha_j\norm{G_i-G_j}^2
 \le\sum_i\alpha_i^2+LE\le L(1+E).
\]
In the inequality, subtract two from every squared distance. The
nonnegative remainders sum to $LE$. Thus the quadratic cost is at most
$\tau^2 L^2(1+E)$. With $\tau=1/(4L^2)$ we save at least
$1/(16L^2)$ per segment. Summing proves the lemma.
\end{proof}

\begin{theorem}[Optimal width of the path example]\label{th:sharp}
With $d\le Ch$ and $b=\min(d,\floor h)$, let
\[
 \eta_0=\left(\sqrt{\log(2d)}
 \left(\frac1d+\frac{\log(2d)}w\right)\right)^{1/3}.
\]
Any sum of tree networks satisfies
\begin{equation}\label{eq:sharp}
 T\ge\gamma^2 M q^{1-O_C(\eta_0)}2^{-O_C(d)}.
\end{equation}
In particular the minimum log total width for $P_b$ in either the
tree or ordered model is $\log(d!)+w+O_C(d+w\eta_0)$, also at fixed
relative error.
\end{theorem}
\begin{proof}
Suppose $\gamma>0$ and $T/\gamma^2<Mq$. For each good box as in
Proposition~\ref{prop:path}, take the better of the two savings from
Lemmas~\ref{lem:price} and~\ref{lem:chain} for each term before applying
the sum inequality. Thus for one and the same term both savings divided by $w$
are at most $R=O_C(d\eta_0^3)$ from~\eqref{eq:R}.
Taking $\eta=C'\eta_0$ with $C'$ sufficiently large forces
$\kappa_j>1-\eta$, since $\eta\to0$ and $d\eta\to\infty$.
Also $\kappa_j\le\log_q(Mq)=O_C(\log(2d))$.
Using $L_*\asymp L_0\log^2(2d)$ in~\eqref{eq:count} gives
$L_*R\log(2d)=o(d)$ and at most $[C''(1+\kappa_j)^2]^d$ boxes.
Since $w/d$ is bounded below, for $\kappa_j\ge1-\eta$,
\[
 (1+\kappa_j)^{2d}\le C_4^d\,2^{w(\kappa_j-1+\eta)}
 = C_4^d W_j/q^{1-\eta}.
\]
Sum over the terms. Finally $d!/M\le g^d$ and $T\le Mq$ is attainable.
\end{proof}

For $d\sim c h/\log h$ and $q=\floor{\sqrt{n/b}}$ the minimum total
width of this family is $n^{c+1/2+o(1)}$. Here $w\eta_0=o(d)$.
For $q=2^{\floor{h/4}}$ the exponent is $c+1/4+o(1)$.
Both statements concern the displayed explicit family, for which
$T\le Mq$ holds over every field.

\subsection{Consequences for ordered simulation}

\begin{proof}[Proof of Theorem~\ref{th:ordering}]
The first assertion follows from Theorem~\ref{th:sharp} and the
$d!s$ simulation. When $d=\omega(h/\log h)$, take
$d'=\min(d,\floor h)$ and multiply the $d'$-block example by a
fixed variable from each remaining block. Contracting these extra
coordinates preserves the target norm and does not increase the error
or the widths. Since $d'\log d'=\omega(h)$ this gives superpolynomial
cost. Conversely, if the displayed growth condition fails there is
a subsequence with $d=O(h/\log h)$, where $d!s$ is polynomial.
For (iii) take $b=\min(d,\floor h)$ in~\eqref{eq:cap}, where
$\kappa_j=O(1)$, and use Proposition~\ref{prop:group} with $l=1$.
This counts summands. Merging equal orders adds their widths and
may violate the individual cap.
\end{proof}

For $d\ge h$ and $h/(1+d/h)^2\ge\log(2h)$, taking $b=\floor h$
in~\eqref{eq:pathcorr} gives
\begin{equation}\label{eq:intermediate}
 d\log\frac{h}{(1+d/h)^2}-O(d)
 \le\log\calW_A(n,d)\le d\log\frac{h}{1+d/h}+O(d).
\end{equation}
In particular $\log\calW_A(n,d)=(1+o(1))d\log h$ when
$h\le d=h^{1+o(1)}$, and it is $\Theta_\delta(d\log h)$
for $h\le d\le h^{3/2-\delta}$ with $0<\delta<1/2$ fixed.

\section{High degree and few summands}\label{sec:high}

\subsection{Random directions for long matchings}

The family of Lemma~\ref{lem:matching} permits two independent choices
of parameters. The number $r$ determines the length of the matching
description. The dimension $p$ in Lemma~\ref{lem:axes} determines the
probability of simultaneous imbalance and the mean width of the sites.
The sign test of Theorem~\ref{th:basic} uses only $p=1$.

\begin{theorem}[Matchings in dimension $p$]\label{th:high}
Let $m$ be the square of the smallest even integer at least $2\sqrt L$.
Use Lemma~\ref{lem:matching} in~\eqref{eq:matching}.
For $1\le p\le L$, a sum $X$ of $t$ tree networks with
$\log_q W\le c\sqrt L$ for a sufficiently small absolute $c$ satisfies
\begin{equation}\label{eq:high}
 \gamma(X,Y)^2\le t\left(2^{-\Omega(Nr/L)}
 +2^{-\Omega(Np/L)}+2^{-\Omega(wN/(L\sqrt{\log(2p)}))}\right).
\end{equation}
The same bound holds with left side one in exact and border computation.
\end{theorem}
\begin{proof}
Partition each restricted tree at scale $L$. This partition depends
only on the format. Draw the record and then the common directions.
For each tree, Lemmas~\ref{lem:matching} and~\ref{lem:axes} bound the failure probability by the
first two terms in~\eqref{eq:high}. If none fails,
\eqref{eq:coarse} gives $D_j=\Omega(N/L)$ for every tree, and
$\Delta(S)=O(\sqrt{\log(2p)})$. Use~\eqref{eq:gammacost}, take a union
bound on failures and average using~\eqref{eq:boxes}.
For exact or border computation, if the right side is less than one,
some record and placement exclude the given format.
\end{proof}

\begin{corollary}\label{cor:ranges}
Fix $C>0$ and sufficiently large $A$ as in Theorem~\ref{th:ordering}.
Let $n,d\to\infty$ with $d\le n^C$. Put
$a=h/\sqrt{\log(2h)}$ and $u=1+d/h$. Then
\begin{align}
 \log\calW_A(n,d)&\gtrsim d\log(1+a/u^2)
                  &&(h\le d\le h\sqrt a),\label{eq:medium}\\
 (h^2ad)^{1/3}&\lesssim\log\calW_A(n,d)\lesssim h\sqrt d
                  &&(d\ge h\sqrt a).\label{eq:frontier}
\end{align}
The lower bounds hold for sums of tree networks.
\end{corollary}
\begin{proof}
Use~\eqref{eq:uppers} for the upper bound.
For $d\ge h\sqrt a$ take $L\asymp(d/\sqrt{\log(2h)})^{2/3}$,
$p,r\asymp a$ with $p,r\le L$. The alternatives are
$\log W=\Omega(h\sqrt L)$ or $\log t=\Omega(ad/L)$, of the same
order. For $h\le d\le h\sqrt a$ use~\eqref{eq:pathcorr} with
$b=\floor a$ when $a/u^2$ is sufficiently large. Otherwise set
$L\asymp p\asymp r\asymp a$ in~\eqref{eq:high}, giving $\Omega(d)$.
All scales may be rounded to positive integers. In these applications
$m=o(d)$ and $r=O(h)$, so the source has polynomial size.
\end{proof}

\subsection{A separate coordinate for each summand}\label{sec:few}

When $t$ is small, a single balanced cut in each tree suffices. We
use one coordinate for each such cut to obtain a common placement.

\begin{proposition}[Few summands]\label{prop:few}
For $d\ge h\to\infty$ there is a polynomial-size example with the
following property. Fix $0<\lambda\le1$. For any tree sum of squared
correlation at least $\lambda$, if
\[
 t\le2^{ch},\qquad t\sqrt{\log(2d)}\log(2t/\lambda)\le c'dh ,
\]
some tree summand must have $\log W_j=\Omega(dh/\sqrt t)$.
Here $c,c'$ are sufficiently small absolute constants.
For exact or border computation take $\lambda=1$.
\end{proposition}
\begin{proof}
Use one group in Lemma~\ref{lem:matching} with $m\asymp d$,
$r\asymp h$, allowing space for the choices.
Take the balanced edge from Proposition~\ref{prop:one} in each
restricted tree. The expansion and bounded differences proof applies
to this one cut by considering its smaller side. At least $c_0m$
pairs cross except on a fraction $2^{-\Omega(h)}$ of the records.
A union bound and~\eqref{eq:boxes} give a record with all the crossing
bounds and squared correlation at least $\lambda/2$. For the exact
or border assertion take $\lambda=1$ and any successful record.

Choose one side of each cut. In coordinate $j$ put $1/\sqrt t$
at the end on that side of every pair crossing cut $j$ and its negative
at the other end. Give noncrossing pairs zero in this coordinate.
Complete to opposite unit vectors in additional dimensions.
Each selected side has vector sum of norm at least $c_0m/\sqrt t$.
If every $\kappa_j<c_0m/(2\sqrt t)$, cutting only the selected edge in
each tree gives $D_j\gtrsim m/t$. Lemma~\ref{lem:price} contradicts
the second hypothesis, since there are at most $m$ sites.
\end{proof}

\section{Parse trees and read restrictions}\label{sec:extensions}

\subsection{Parse trees and interval circuits}

In a syntactically set-multilinear circuit, addition preserves the
set of blocks and binary multiplication takes a disjoint union.
We use inputs linear in a single block, allowing scalar edge weights.
A parse tree chooses one child at each addition and both at each
multiplication, duplicating shared gates as needed. Its type keeps
the ordered binary multiplication tree and the block labels of
the leaves, as in the set-multilinear setting of~\cite{ST}.

\begin{proposition}\label{prop:parse}
A size-$s$ circuit on $d$ blocks has at most
$(C\min\{d,\log(2s)\})^d$ types. The contribution of each type
is a tree tensor network of width at most $s$.
For $d\le n^C$, the worst-case minimum number of types needed by
polynomial-size circuits computing outputs of polynomial-size
set-multilinear ABPs is $\min(d,h)^d2^{\pm O(d)}$.
\end{proposition}
\begin{proof}
There are fewer than $4^d$ ordered shapes. For a fixed shape put
$b=\ceil{\log(2s)}$. Count leaves from below, marking a vertex and
returning zero when the count reaches $b$. This gives at most $d/b$
marks, each with fewer than $2b$ leaves left after removing the closest
marked descendants. The marks depend only on the shape. Record the
gate at each mark. Its scope minus those of its closest marked
descendants gives the set of remaining block labels there. Use $[d]$
at the top if unmarked. There are at most $s^{d/b}(2b)^d$ labellings,
and also at most $d!$.

On each edge store the gate entering the subtree. At an internal
vertex sum weights over addition paths from the entering gate to
a multiplication gate with the prescribed ordered child gates.
At leaves sum the corresponding paths to inputs with the required
block. The root entry is fixed. Distributivity gives the claimed
network. Apply~\eqref{eq:cap} to the sum over types for the lower bound. For the upper bound the standard
gate per ABP state, summing predecessor outputs multiplied by edge
labels, gives a polynomial-size set-multilinear circuit.
\end{proof}

\begin{corollary}[Interval circuits]\label{cor:ic}
For $d=O(h)$ the path polynomial with $b=\min(d,\floor h)$
requires total size $d!2^{-O(d)}$ in a sum of interval circuits.
For $d\le n^C$ it requires at least $\min(d,h)^d2^{-O(d)}$
polynomial-size components.
\end{corollary}
\begin{proof}
A $\pi$-interval circuit~\cite{AR} uses only intervals in that order.
Orient multiplication gates by their left and right intervals.
The types now differ only by parenthesization and number at most $4^d$.
The total width of the resulting tree sum is at most $4^d$ times
the total size of the circuits. Use Theorem~\ref{th:sharp} in the
first case and~\eqref{eq:cap} in the second. The same argument applies
to border computation and fixed relative error.
\end{proof}
The factor $4^d$ prevents this reduction from giving
Theorem~\ref{th:interval} for general interval circuits at high degree.

\subsection{Read-once oblivious programs}

For ordinary multilinear targets, Ramya and Raghavendra Rao~\cite{RR}
studied sums of read-once oblivious ABPs. Ghosal and Raghavendra
Rao~\cite[Theorem~2]{GR} obtained a separation with a small multilinear
ABP source and polynomial-size summands. Theorem~\ref{th:interval}
with $n=2$ allows arbitrary summand widths.

Sending block $i$ to $1,z_i,\ldots,z_i^{n-1}$ identifies its
coefficient vector with that of a univariate polynomial. In a
read-once oblivious ABP, truncate the entries of each matrix to degree
$n-1$ in its variable and insert identity matrices for omitted variables.
Since each variable occurs in only one layer, this is exactly the
projection onto the target coefficient box. Extracting coefficients
then gives an ordered tensor representation of the same width.
The mapped source has a polynomial-size general ABP by expanding
univariate labels into paths. All ordered-sum lower bounds transfer
to this problem with individual degree at most $n-1$ in the target.

\Needspace{11\baselineskip}
\subsection{Prescribed multiplicities}

\begin{proposition}\label{prop:mult}
Suppose each term follows a prescribed word, which may vary between
terms, reading block $i$ exactly $k_i\ge1$ times with homogeneous
linear labels. Write $D=\sum_i k_i\le C\log n$.
Every size-$s$ general ABP computing a polynomial of multidegree
$(k_1,\ldots,k_d)$ has a simulation of total width at most
$sD!/\prod_i k_i!$. Conversely, a polynomial-size example requires
\[
 T\ge\lambda\,\frac{D!}{\prod_i k_i!}\,2^{-O_C(D)}
\]
with $\lambda=1$ for exact and border computation.
\end{proposition}
\begin{proof}
There are $D!/\prod_i k_i!$ words. For each, the constant-path
construction of Section~\ref{sec:sim} uses width at most $s$.
For the lower bound use~\eqref{eq:path} on
$D$ fine blocks with $b=\min(D,\floor h)$, $q=2^{\floor{h/4}}$,
and merge disjoint sets
of $k_i$ fine blocks. Each merged block uses at most $k_i bq^2\le n$
variables for large $n$. Project onto monomials using each fine block
once. A word contributes at most $\prod_i k_i!$ ordered programs
of the same width, one for each set of bijections between occurrences
and fine blocks. The target survives and the error cannot increase.
Apply Theorem~\ref{th:sharp}. The bijection uses disjoint fine-block
variables and homogeneous linear labels. It need not hold for repeated
univariate reads.
\end{proof}

\section{Limits of a common placement}\label{sec:limit}

The bounds in~\eqref{eq:intermediate} and~\eqref{eq:frontier} leave a
gap at high degree. We quantify a limitation of the argument that fixes
one path record and then tries to exclude every summand by minimizing
the delivery cost in Lemma~\ref{lem:price}. Only elementary geometry
and counting are used below.

\begin{lemma}\label{lem:permlist}
For $l$ positions there is a list of at most $C l^2\log(2l)$
permutations with the following property. Given arbitrary vectors
$a_i$ in a real Hilbert space with $\norm{a_i}\le2$ and
$\norm{\sum_i a_i}\le2$, some permutation on the list has all
partial sums of norm at most $C'\sqrt l$.
\end{lemma}
\begin{proof}
Subtract the mean to obtain $b_i$. For $l\ge2$ let $S_j$ be the
first $j$ terms summed in a uniform random order.
The process $S_j/(l-j)$ is a martingale for $j<l$, since the
next conditional mean is $-S_j/(l-j)$. Sampling without replacement gives
\[
 \E\norm{S_j}^2=\frac{j(l-j)}{l(l-1)}\sum_i\norm{b_i}^2.
\]
Apply the maximal inequality for the squared norm of the martingale
on the first half. The probability that some $\norm{S_j}>D\sqrt l$
there is $O(D^{-2})$. Reverse the order for the other half.
Restoring the mean costs at most two. Thus at least half the permutations
work for a sufficiently large constant.

Divide each Gram matrix entry in $[-4,4]$ into cells of length $1/l$,
and take one feasible representative of each nonempty box. There are
at most $(Cl)^{l^2}$ representatives. For each prefix, squared norms
differ by at most $l$ within a box. Independent sampling and a union
bound give the list, enlarging $C'$ to cover the rounding error.
The case $l=1$ is immediate.
\end{proof}

Consider a path, or a disjoint union of paths in concatenation order,
with $q$ letters per edge. Allow arbitrary Euclidean placements of
edge ends. One may split a letter into independent letters whose
dimensions multiply to $q$. For a proposed order $\sigma$ and uniform
internal dimension $W$, assign a generating site $z_i$ to the block
at position $i$. The cost is the sum of the distances to deliver each
output index, weighted by its log dimension, plus
$(\log W)\sum_{i<d}\norm{z_i-z_{i+1}}$.
The target cost is the sum of the weighted distances between paired
ends.

\Needspace{10\baselineskip}
\begin{proposition}\label{prop:limit}
Suppose all concatenation orders considered occur in a size-$s$
set-multilinear ABP. For $1\le l\le d$ there is a list of at most
\begin{equation}\label{eq:list}
 s^{\ceil{d/l}-1}\big(C l^2\log(2l)\big)^{\ceil{d/l}}
\end{equation}
orders of dimension $W=\ceil{q^{C'\sqrt l}}$ such that, for every
path record and every placement, some listed order has cost at least
the target cost for \emph{every} choice of generating sites.
For~\eqref{eq:path} and $l\le b$ the list can have size $(Cb/l)^d$.
\end{proposition}
\begin{proof}
For an edge with sites $x,y$, use the unit direction of $x-y$ at
$x$ and its negative at $y$, choosing any opposite pair if $x=y$.
For a split letter weight the directions by the log dimensions
divided by $w=\log q$. Let $a_i$ be their sum at block $i$. Along a
contiguous part of the original path order only its two boundaries
can contribute, so the vector sum has norm at most two. An original
prefix has norm at most one. Record the length-$l$ boundaries as in
Proposition~\ref{prop:group}, and for each resulting set of blocks
use Lemma~\ref{lem:permlist}. Some concatenation $\sigma$ of the
listed orders has all partial sums $S_i$ of norm at most $1+C''\sqrt l$.
This proves the count~\eqref{eq:list}. In~\eqref{eq:path} partition
each group separately and assign its blocks to its pieces. This gives
at most $\ceil{b/l}^d$ assignments and the lists contribute $2^{O(d)}$.

For a unit direction $v$ as above,
$\norm{x-z_i}+\norm{y-z_j}\ge\norm{x-y}-\ip{v}{z_i-z_j}$.
Thus the possible reduction in delivery cost is at most
\[
 w\sum_i\ip{a_{\sigma(i)}}{z_i}
 =w\sum_{i<d}\ip{S_i}{z_i-z_{i+1}}
 \le w(1+C''\sqrt l)\sum_{i<d}\norm{z_i-z_{i+1}}.
\]
The internal cost covers this quantity.
\end{proof}

For polynomial $s$, $q\le n$, $d\le n^C$, take $l\asymp d^{2/3}$.
The sum of the listed widths is $2^{O(hd^{1/3})}$.
Thus a comparison requiring every term to have a strict saving in
one common placement after fixing one record cannot prove a larger
order in the exponent. For~\eqref{eq:path}, putting $u=1+d/h$ and taking $l\asymp u^2\le b$
gives log total width at most $d\log(b/u^2)+O(d)$ when $d\ge h$.
The order can depend on both the record and the placement.
An actual simulation would have to realize all records with one
choice of local tensors.

\paragraph{Author contributions and use of generative AI.}
The authors provided the research ideas and guided the direction of the
investigation. OpenAI's Codex was used in developing mathematical
arguments, checking proofs and references, running finite computations,
and preparing the manuscript. The authors personally checked the
correspondence between the formal statements in Lean and the mathematical
claims in the paper and take full responsibility for the work.

\bookmarksetup{startatroot}
\pdfbookmark[1]{Formal Verification}{formal-verification}
\section*{Formal Verification}
Using Lean 4 and Mathlib, we formalized the main results
of Part I and all intermediate results used in their proofs.
The Lean sources are in \texttt{anc/}, with build instructions in \texttt{anc/README.md}.

\clearpage
\bookmarksetup{startatroot}
\pdfbookmark[1]{References}{references}

\end{document}